\documentclass[a4paper,11pt]{article}
\usepackage[T1]{fontenc}
\usepackage{jheppub} 

\usepackage{xcolor}
\usepackage{bbm}
\usepackage{graphicx}
\usepackage{subcaption}
\usepackage{comment}
\usepackage{tikz}
\usepackage{scalerel}

\newcommand{\Eq}[1]{eq.~\eqref{eq:#1}}

\newcommand{\Fig}[1]{fig.~\ref{fig:#1}}
\newcommand{\Figs}[2]{figs.~\ref{fig:#1} and \ref{fig:#2}}

\newcommand{\Sec}[1]{sec.~\ref{sec:#1}}

\newcommand{\App}[1]{app.~\ref{app:#1}}

\newcommand{\Reff}[1]{ref.~\cite{#1}}
\newcommand{\Reffs}[1]{refs.~\cite{#1}}
\newcommand{\izero}{\ensuremath{s}}
\newcommand{\jewel}{JEWEL}
\newcommand{\pythia}{\textsc{Pythia}}

\newcommand{\df}{\mathrm{d}}

\newcommand{\si}{\sigma}

\usepackage[normalem]{ulem}

\newcommand{\nn}{\nonumber}

\definecolor{ao}{rgb}{0.0, 0.5, 0.0}
\colorlet{colsp}{ao}
\definecolor{diskfill}{rgb}{0.47, 0.76, 0.92}
\definecolor{annulusfill}{rgb}{0.95, 0.58, 0.10}

\definecolor{cornflowerblue}{rgb}{0.39, 0.58, 0.93}
\definecolor{coralred}{rgb}{1.0, 0.25, 0.25}
\colorlet{coli1}{cornflowerblue}
\colorlet{coli2}{coralred}

\title{Probing Jet Quenching Dynamics with \\ Higher- and Lower-Point Energy Correlators}

\author[a]{Samuel Alipour-fard,}

\author[b,c]{Ankita Budhraja,}

\author[a]{Arjun Srinivasan Kudinoor,}

\author[a]{Jesse Thaler,}

\author[b,d]{Wouter J.~Waalewijn}

\affiliation[a]{
Center for Theoretical Physics -- a Leinweber Institute, Massachusetts Institute of Technology,
\\
77 Massachusetts Avenue, Cambridge, MA 02139, U.S.A.
}
\affiliation[b]{
Nikhef, Theory Group, Science Park 105, 1098 XG, Amsterdam, The Netherlands
}
\affiliation[c]{LIP, Av. Prof. Gama Pinto, 2, P-1649-003 Lisboa, Portugal}
\affiliation[d]{
Institute of Physics, University of Amsterdam, Science Park 904, Amsterdam, 1098 XH, The Netherlands
}

\emailAdd{samuelaf@mit.edu}
\emailAdd{abudhraj@nikhef.nl}
\emailAdd{kudinoor@mit.edu}
\emailAdd{jthaler@mit.edu}
\emailAdd{w.j.waalewijn@uva.nl}

\preprint{MIT-CTP/6180}

\abstract{
Energy correlators are a class of jet substructure observables that have recently attracted considerable interest due to their ability to separate physics at different scales, suppress soft radiation, and simplify the connection to the underlying theory.
We show the potential of higher- and lower-point energy correlators to distinguish different aspects of jet quenching, using simulated data from the Hybrid Model and \jewel\ to probe various mechanisms of jet--medium interactions.
We consider both projected and resolved energy correlators and define an analytic continuation of the resolved 3-point correlator in the angular weights $\nu_1$ and $\nu_2$, corresponding effectively to an $N$-point correlator with $N=1+\nu_1+\nu_2$.
This analytic continuation is made computationally tractable through a recently introduced parametrization that provides a dramatic speed-up. 
We analyze the differences between nucleus-nucleus (here, PbPb) and proton-proton (pp) collisions, as well as the separate effects of the wake and Moli\`ere scattering in the Hybrid Model and of recoil in \jewel{}.
To quantify the discrimination power of energy correlators for these samples, we introduce a new statistical tool called the Correlation-Aware Triangular (CAT) discrimination, which accounts for correlations arising when individual events contribute to multiple histogram bins.
We find that analytically extending the $N$-point correlator to $N<1$ roughly doubles the discrimination between jets in pp and PbPb collisions, and that resolving additional radiation more than doubles it again.
Interestingly, we find that the differences between jet quenching models are of the same order or even larger than their differences with the corresponding pp baselines.
The large spread among model predictions suggests that measurements of these energy correlators could place strong constraints on jet quenching dynamics.
}

\begin{document}
\maketitle
\flushbottom

\section{Introduction}

Droplets of hot, deconfined, strongly-interacting matter from quantum chromodynamics (QCD), conventionally called quark-gluon plasma (QGP), are formed in ultra-relativistic collisions of heavy ions like those at the Relativistic Heavy Ion Collider (RHIC) and the Large Hadron Collider (LHC)~\cite{PHENIX:2004vcz,BRAHMS:2004adc,PHOBOS:2004zne,STAR:2005gfr,Gyulassy:2004zy,ALICE:2010suc,ALICE:2010yje,ATLAS:2010isq,CMS:2011iwn}.
This phase of QCD provides access to the collective dynamics and properties of quarks and gluons at extreme densities and temperatures.
A particularly compelling way to study the properties of QGP is by analyzing heavy-ion collision events in which high-energy jets are  produced and subsequently modified by their interactions with the medium.

Jets originate from hard scatterings between incident nuclei in which quarks or gluons (collectively referred to as partons) with high virtuality are produced.
In vacuum, each parton relaxes its virtuality down to the QCD confinement scale via successive splittings, producing a spray of partons with lower virtuality within some cone-shaped region, called a jet.
In heavy-ion collisions, in which a droplet of QGP is formed, these partons will plow through the evolving QGP medium.
There is a range of different possible mechanisms to describe parton-medium interactions (for reviews, see e.g.~\cite{Cao:2020wlm,Cunqueiro:2021wls,Wang:2025lct}).
For example, when partons lose energy and momentum in the Hybrid Model~\cite{Casalderrey-Solana:2014bpa}, they produce ``wakes'' in the medium~\cite{Casalderrey-Solana:2016jvj}.
In addition, energetic partons inside jets can undergo rare, hard $2 \rightarrow 2$ elastic scatterings with quasiparticles in the QGP~\cite{DEramo:2018eoy}, known as \textit{Moli\`ere scatterings} due to their QED analogue~\cite{Moliere:1947zza, Moliere:1948zz, Moliere:1955zz}.
Both kinds of interactions modify the substructure of the resulting jets, making jet substructure observables sensitive to the microscopic structure and physical properties of the QGP, as well as to its dynamical response to the energy and momentum deposited by the jets.

In this paper, we study the extent to which the mechanisms describing the interactions between the jet partons and QGP can be distinguished using a class of jet substructure observables called energy correlators.
Jet substructure has been studied extensively, both theoretically and experimentally, for jets in pp collisions (see \Reffs{
Abdesselam:2010pt,Altheimer:2012mn,Altheimer:2013yza,Adams:2015hiv,Larkoski:2017jix,Kogler:2018hem,Marzani:2019hun,Kogler:2021kkw} for reviews and community reports). 
Energy correlators characterize this substructure through correlation functions $\langle \mathcal{E}(\vec{n}_1) \cdots \mathcal{E}(\vec{n}_N) \rangle$ of asymptotic energy flux operators $\mathcal{E}$.
Such energy correlator observables were proposed early in the study of $e^+e^-$ collisions as a way to test perturbative QCD~\cite{Basham:1978bw,Basham:1977iq,Ellis:1978ty,Basham:1979gh,Basham:1978zq}.
They were later given operator definitions and identified as interesting observables in generic theories~\cite{Hofman:2008ar}, and have seen significant advances in recent years (see \cite{Moult:2025nhu, Liu:2026kal} for a review).

A rapidly growing body of theoretical work has developed energy correlators as probes of jet evolution and medium response in the QGP produced in heavy-ion collisions~\cite{Andres:2022ovj,Andres:2023xwr,Andres:2023ymw,Barata:2023zqg,Yang:2023dwc,Barata:2023bhh,Barata:2024nqo,Andres:2024ksi,Bossi:2024qho,Andres:2024hdd,Xing:2024yrb,Barata:2024ukm,Barata:2024bmx,Singh:2024vwb,Apolinario:2025vtx,Barata:2025fzd,Budhraja:2025ulx,Barata:2026pgh,Saraswat:2026izn,Yang:2026bsk,Singh:2026qsa}.
Following the first measurements of energy correlators in jets in pp collisions~\cite{CMS:2024mlf,ALICE:2024dfl,STAR:2025jut}, CMS has observed significant modifications of the two-point energy correlator in PbPb collisions relative to the pp baseline~\cite{CMS:2025ydi}, and preliminary ALICE measurements show related modifications over a complementary kinematic range~\cite{Rai:2025}.

To date, many studies of energy correlators in heavy-ion collisions have focused on two-point correlators.
An important bottleneck is the computational time for evaluating higher-point correlators in the high-multiplicity environments of heavy-ion collisions, which scales like $\mathcal{O}(M^N)$ for the $N$-point correlators of $M$ particles.
Recently, several of us introduced a new parametrization of $N$-point correlators with improved computational and visualization properties~\cite{Alipour-fard:2024szj}.
Using this parametrization, projected $N$-point energy correlators (PENCs), in which shape information is integrated out and only the overall size is kept, can be evaluated in $\mathcal{O}(M^2 \log M)$ time, independently of $N$.
This includes the analytic continuation in $N$ to non-integer values, which plays an important role in this work and would be daunting computationally in the original parametrization~\cite{Chen:2020vvp,Budhraja:2024tev}.
While some discussion beyond projected correlators was given in \Reff{Alipour-fard:2024szj}, here we more systematically discuss resolved $N$-point energy correlators (RENCs), in which further details of the shape are kept, while maintaining the flexibility of analytic continuation and the reduction in computational cost.

For jet quenching studies in particular, we find it beneficial to analytically continue the resolved $3$-point energy correlator (RE3C) by applying $\nu_1$- and $\nu_2$-point projections to two resolved emissions.
Together with the special particle introduced by our parametrization~\cite{Alipour-fard:2024szj}, these projections correspond effectively to an $N$-point correlator with $N=1+\nu_1+\nu_2$, organizing the generalized RE3Cs into a family of observables analogous to the PENCs.
We use these generalized RE3Cs to investigate medium-induced modifications to the substructure of jets in two models that implement jet--medium interactions: the Hybrid Strong/Weak Coupling Model (the Hybrid Model)~\cite{Casalderrey-Solana:2014bpa} and the Jet Evolution With Energy Loss (JEWEL) model~\cite{Zapp:2013vla}.
We find for PENCs that the $N\to0$ limit is particularly powerful for resolving medium effects, and that this is further enhanced through the multi-particle correlations probed by the RE3Cs.
We also discuss the differences between these models revealed by our observables.

Unlike typical collider observables, which take on a single value for each jet (or event), energy correlators yield distributions for each individual jet, with the final result the average of such distributions.
A systematic study of the performance of energy-correlator-based observables requires taking these intra-jet correlations between different bins into account.
To achieve this, we introduce a new statistical tool called the Correlation-Aware Triangular (CAT) discrimination.
For single-valued collider observables, the well-established triangular discrimination $\Delta[p,q]$~\cite{Topsoe:2000} (also known as the Vincze–Le Cam divergence~\cite{Vincze:1981,LeCam:1986} and classifier separation~\cite{hoecker2009tmvatoolkitmultivariate,Gras:2017jty}) quantifies the degree to which two probability distributions $p(x)$ and $q(x)$ differ.
With the factor of $1/2$ in our convention, $\Delta[p,q] = 0$ implies that $p(x)$ and $q(x)$ are identical, while $\Delta[p,q] = 1$ implies they are non-overlapping, though this interpretation of $\Delta[p,q]$ as a measure of similarity assumes that individual samples from the feature space $x$ are independent and identically distributed (i.i.d.).
The CAT discrimination $\widetilde{\Delta}[p,q]$ generalizes this to the case of non-i.i.d.\ data, which is needed to treat energy-correlator-based observables, while preserving much of the intuition behind the triangular discrimination.

The outline of this paper is as follows.
In \Sec{models}, we briefly review the theoretical underpinnings of the Hybrid Model and \jewel.
In \Sec{rencs}, we review the new energy-correlator parametrization of \Reff{Alipour-fard:2024szj} and extend it to resolve further details of the energy flow.
The CAT discrimination is introduced in \Sec{stats}, with technical details about its behavior relegated to the appendix.
Our results showing the ability of energy correlators to distinguish different jet quenching models are presented in \Sec{results}, and we conclude in \Sec{conc}.

\section{Jet Quenching Models}
\label{sec:models}

Before describing the two models in detail, we summarize their central distinction with regards to jet quenching.
The Hybrid Model (sec.~\ref{sec:hybrid}) uses a strong-coupling-inspired prescription for soft energy loss and models the deposited energy and momentum as a hydrodynamic wake, while treating sufficiently hard Moli\`ere scatterings perturbatively.
By contrast, \jewel~(sec.~\ref{sec:jewel}) describes jet–medium interactions perturbatively as scatterings from partonic medium constituents, and the resulting recoils remain partons and do not constitute a hydrodynamic wake.

\subsection{The Hybrid Strong/Weak Coupling Model}
\label{sec:hybrid}

The Hybrid Strong/Weak Coupling Model (Hybrid Model for short) is a phenomenological model of jet quenching.
It describes the multi-scale dynamics of jet production and jet evolution through a strongly-coupled plasma by treating physics at long length scales as strongly coupled and at short length scales as weakly coupled.
The Hybrid Model was first introduced in \Reff{Casalderrey-Solana:2014bpa} and is extensively described in \Reffs{Casalderrey-Solana:2015vaa,Casalderrey-Solana:2016jvj,Hulcher:2017cpt,Casalderrey-Solana:2018wrw,Casalderrey-Solana:2019ubu,Hulcher:2022kmn,Bossi:2024qho, Kudinoor:2025ilx, Kudinoor:2025gao}.
Parton showers result from the relaxation of the virtuality of hard partons, with initial virtuality $Q \sim p_{T}^{\rm jet}$, down to the QCD confinement scale via successive splittings, and are implemented in the Hybrid Model using {\pythia} 8~\cite{Sjostrand:2014zea}.
Nuclear modifications of the initial-state parton distributions in PbPb collisions relative to pp collisions are incorporated using the EPS09 nuclear PDFs~\cite{Eskola:2009uj}.

As hard partons in jets plow through the expanding and cooling droplet of QGP, they experience low-momentum exchanges with the strongly-coupled medium.
The momenta of these exchanges are of the order of the plasma temperature $T$, which is comparable to the QCD confinement scale and therefore cannot be computed perturbatively.
The energy and momentum lost by each hard parton are instead computed holographically in the limit of infinite coupling and large $N_c$~\cite{Chesler:2014jva,Chesler:2015nqz}.
The holographic energy loss rate for an energetic color charge in the fundamental representation which has already traveled a distance $x$, in the fluid rest frame, is given by
\begin{equation}
\label{eq:elossrate}
   \left.
   \frac{\df E}{\df x}
   \right|_{\rm strongly~coupled}
   =
   - \frac{4}{\pi}\, \frac{E_{\rm in}}{x_{\rm stop}}\, \frac{x^2}{x_{\rm stop}^2} \frac{1}{\sqrt{1-(x/x_{\rm stop})^2}}\,,
\end{equation}
where $E_{\rm in}$ is the parton's initial energy and $x_{\rm stop}\equiv  E_{\rm in}^{1/3}/(2{T}^{4/3}\kappa_{\rm sc})$ is the maximum distance the parton can travel within the plasma before completely thermalizing.
Here, $\kappa_{\rm sc}$ is an $\mathcal{O}(1)$ parameter that quantifies the strength of the energy loss experienced by energetic partons.
For QCD, $\kappa_{\rm sc}$ is determined by fitting Hybrid Model calculations to existing experimental measurements of high-$p_T$ hadron and jet suppression at the LHC~\cite{Casalderrey-Solana:2018wrw}, and we specify the values of $\kappa_{\rm sc}$ used in this work below.
For gluons, $\kappa_{\rm gluon} = (C_A/C_F)^{1/3} \kappa_{\rm sc} = (9/4)^{1/3} \kappa_{\rm sc}$, resulting in a shorter stopping distance than for quarks~\cite{Gubser:2008as}.
To apply \Eq{elossrate}, the parton shower generated by \pythia\ is endowed with a spacetime structure by assigning each parton a lifetime $\tau=2E/Q^2$ between successive splittings.
The location of the hard scattering is placed in the transverse plane using a collision density obtained from a Glauber model, with the shower assigned a random azimuthal orientation.
The shower is then embedded in a spacetime-dependent hydrodynamic background describing the expanding QGP~\cite{Shen:2014vra}, and the energy-loss rate is applied to each parton using the local plasma temperature $T$ provided by this background.

The energy and momentum lost by each parton in the shower are deposited into the medium, exciting a hydrodynamic wake in the QGP droplet.
In the Hybrid Model, jet-induced wakes are implemented by generating soft hadrons from a spectrum obtained by applying the Cooper--Frye prescription~\cite{PhysRevD.10.186} to the jet-induced perturbation of the QGP stress-energy tensor.
This spectrum is derived under three simplifying assumptions: the background fluid is longitudinally boost invariant, the jet-induced perturbation stays close in rapidity to the jet, and its perturbation of the Cooper--Frye spectrum is small at all momenta.
Consider a jet with initial energy $E$, azimuthal angle $\phi_j$, and rapidity $y_j$ that has lost energy $\Delta E$ and transverse momentum $\Delta p_{T}$ to the plasma.
The jet-induced perturbation to the spectrum of hadrons, coming from the freeze-out of the resulting wake, is given by~\cite{Casalderrey-Solana:2016jvj} 
\begin{align}
\label{eq:onebody}
E\,\frac{\df \Delta N}{\df^3p}=&\frac{1}{32 \pi} \, \frac{m_T}{T^5} \, \textrm{cosh}(y-y_j)  e^{-\frac{m_T}{T}\, \textrm{cosh}(y-y_j)} \nonumber \\
 &\times \biggl[ p_{T} \Delta p_{T} \cos (\varphi-\varphi_j) +\frac{1}{3}m_T \, \Delta E \, \frac{\textrm{cosh}(y-y_j)}{\cosh y_j} \biggr] \, .
\end{align}
Here, $\Delta N$ denotes the change in the number of particles with 3-momenta $p$ produced by the jet-induced perturbation of the medium.
The variables $y$, $\varphi$, $p_{T}$, and $m_T$ denote the rapidity, azimuthal angle, transverse momentum, and transverse mass of the emitted wake hadrons.
Since $m_T=\sqrt{p_T^2+m^2}$ depends on the hadron mass, \Eq{onebody} is understood separately for each hadron species.
In the Hybrid Model implementation, wake particles are sampled as pions with $95\%$ probability and protons with $5\%$ probability.
Hadrons are sampled from \Eq{onebody}, after which a Metropolis algorithm adjusts the ensemble to reproduce the four-momentum deposited by the jet to within 0.4 GeV, while preserving the desired one-body distribution~\cite{Casalderrey-Solana:2016jvj}.

The Hybrid Model also implements rare, perturbative $2 \rightarrow 2$ elastic scatterings (known as Molière scatterings) of jet partons off massless quark- and gluon-like quasiparticles in the medium~\cite{Hulcher:2026dht}.
In each scattering, the jet parton is deflected and the struck medium parton recoils.
Both outgoing partons subsequently propagate through the medium, lose energy and momentum, excite wakes, and may scatter again.
Large momentum exchange is enforced by requiring that the squared momentum transfer between the jet parton and the medium quasiparticle is much larger than the squared Debye mass $m_D^2=g_s^2T^2\bigl(N_c+N_f/2\bigr)/3$, where we take $N_c = N_f = 3$.
In particular, the Mandelstam variables $t$ and $u$ are required to satisfy $|t| > a \, m_D^2$ and $|u| > a \, m_D^2$, where $a = 10$ for reasons described in \Reff{Hulcher:2026dht}.
Transverse momentum kicks below the hard-scattering threshold are not computed perturbatively.
Instead, their cumulative effect is modeled as Gaussian transverse momentum broadening~\cite{Casalderrey-Solana:2016jvj, Hulcher:2026dht}, since the transverse momentum distribution of an energetic parton propagating through a strongly coupled 
liquid is Gaussian~\cite{Liu:2006ug,DEramo:2010wup,DEramo:2012uzl}.
Over a distance $\delta x$, a jet parton acquires a mean transverse momentum squared $\langle k_\perp^2\rangle=K T^3 \delta x$, with $K=15$ chosen to ensure a smooth matching of the Gaussian probability distribution for nonperturbative transverse momentum kicks and the non-Gaussian perturbative Moli\`ere scatterings.

Following \Reff{Hulcher:2026dht}, we use $\kappa_{\rm sc}=0.404$ for calculations without the effects of Moli\`ere scattering and $\kappa_{\rm sc}=0.37$ for calculations with the effects of Moli\`ere scattering. The reduction in $\kappa_{\rm sc}$ compensates for the additional energy loss due to elastic scatterings, such that the nuclear modification factors $R_{AA}$ for inclusive jets and charged hadrons remain approximately unchanged when Moli\`ere scattering is included in the model.

An important technical feature of the Hybrid Model is the presence of effective particles with negative momentum.
For example, the term in \Eq{onebody} proportional to $\Delta p_T\cos(\phi-\phi_j)$ can make the spectrum negative in regions opposite to the  jet parton, representing a depletion of hadrons relative to the QGP background.
In the Monte Carlo implementation, these depletions are represented by effective ``negative-wake'' particles carrying negative four-momentum.
They should not be interpreted as physical final-state particles with negative energy, but as bookkeeping devices that encode the absence of energy and momentum from the otherwise unperturbed medium.
A closely related negative contribution arises in Molière scattering: when a thermal quasiparticle recoils after being struck by a jet parton, the original thermal particle must be removed from the background, leaving a corresponding ``hole'' with negative momentum.
The details of how the negative wake particles and Molière holes (collectively referred to as ``negative particles'') are sampled and treated in the Hybrid Model are described in \Reffs{Casalderrey-Solana:2016jvj, Bossi:2024qho, Hulcher:2026dht}.

Before computing jet observables, we remove these negative contributions using the constituent-subtraction procedure described in app.~B of \Reff{Bossi:2024qho}.
Negative particles are locally subtracted from nearby positive particles, which can be either hadrons sampled from the positive part of the wake spectrum or particles originating from the parton shower.
Negative–positive particle pairs are ordered by their separation in the rapidity–azimuth plane, and subtraction is performed only for pairs within a maximum distance \(R_{\rm sub}=0.3\).
For each pair, the smaller transverse momentum \(p_T\) is subtracted from the larger, with an analogous subtraction applied to the effective mass parameter \(m_\delta\equiv m_T-p_T\), while the particles’ rapidities and azimuthal angles are kept fixed.
The treatment of negative wake particles and Molière holes is particularly important for the fractionally-weighted energy correlators considered below.
If the negative particles were instead retained explicitly, scalar momentum sums such as $z_{\rm disk}$ in \Eq{zdisk-def} below could become negative, and raising them to non-integer powers would then yield complex values.
This subtraction procedure for negative particles therefore allows the correlators to be evaluated on a physically meaningful, non-negative energy flow.

\subsection{Jet Evolution With Energy Loss (\jewel{})}
\label{sec:jewel}

{\jewel}, short for \emph{Jet Evolution With Energy Loss}, is a Monte Carlo event generator designed to describe the evolution of QCD parton showers in the presence of a dense and strongly interacting medium~\cite{Zapp:2012ak,Zapp:2013vla}.
In \jewel, jet–medium interactions are described perturbatively as scatterings off quasi-free partonic constituents of the medium.
These scatterings both transfer energy and momentum directly and modify the radiation pattern of the parton shower.
Direct momentum transfers are regulated using Debye screening, while the associated radiation is governed by formation times and interference between emissions, the QCD analogue of the Landau-Pomeranchuk-Migdal (LPM) effect~\cite{Baier:1996sk,Zakharov:1997uu,Wiedemann:2000za}.

In this work, we use {\jewel{}} version 2.3.
The hard scattering process and associated initial-state radiation are generated using a modified version of {\pythia{}}~6.4~\cite{Sjostrand:2006za}, which employs a virtuality-ordered parton shower.
{\jewel} then generates the final-state shower, interleaving the shower evolution with interactions with the surrounding medium, treated probabilistically within perturbative QCD.
After the in-medium evolution is completed, the resulting partonic final state is passed back to {\pythia{}} for hadronization using the Lund string fragmentation model.

Medium interactions in \jewel\ are computed using standard $2\to2$ matrix elements, supplemented by parton showers that account for possible additional radiation.
The total cross section for the scattering of a parton of type $i$ with energy $E$ in a medium of temperature $T$ is given by
\begin{equation}
    \sigma_i(E,T)
    =
    \int_0^{|\hat t|_{\rm max}(E,T)}
    \mathrm{d}|\hat t|
    \int_{x_{\rm min}}^{x_{\rm max}}
    \mathrm{d}x
    \sum_{j}
    f_j^i(x,|\hat t|)\,
    \frac{\mathrm{d}\hat\sigma_j}{\mathrm{d}\hat t}
    \bigl(x\hat s,|\hat t|\bigr)\,.
\end{equation}
Here, $\hat t$ is the Mandelstam variable for the $2\to2$ scattering between the medium and jet parton.
The parton distribution function $f_j^i(x,|\hat t|)$ takes into account possible initial-state radiation off the energetic parton prior to the scattering with the medium parton.
We use the default CT14nlo PDF set~\cite{Dulat:2015mca} throughout and do not use nuclear PDFs for generating our PbPb event samples from JEWEL.

Regulating the infrared behavior using the Debye mass $\mu_D$, the partonic cross section takes the following schematic form:
\begin{equation}
    \frac{\mathrm{d}\hat\sigma}{\mathrm{d}\hat t}
    =
    2\pi\, C_R\, \alpha_s^2(|\hat t|+\mu_D^2)\, \frac{1}
    {\left(|\hat t|+\mu_D^2\right)^2} \biggl[1+ \mathcal{O}\Bigl(\frac{|\hat t|}{\hat s}\Bigr)\biggr]\,,
\end{equation}
where $C_R$ is $C_F$ ($C_A$) for quarks (gluons) and the expression after $\alpha_s$ is the scale at which it is evaluated.

A distinctive feature of {\jewel{}} is its treatment of the interplay between vacuum-like emissions and medium scatterings, with the competition between these two governed by their formation times.
As in \Sec{hybrid}, formation times scale as $\tau \sim E/Q^2$, where $E$ is the energy of the emitting parton and $Q^2 \sim k_{\perp}^2 \sim E^2 \theta^2$ is the virtuality, with $k_\perp$ the transverse momentum and $\theta$ the angle of the emission.
When a rescattering with a medium parton occurs during the formation time of an existing shower emission, i.e.~the rescattering scale exceeds the current shower scale, the emission is discarded and the shower is instead restarted at the scale of the rescattering.
Softer rescatterings still transfer energy and momentum but do not reset the shower.

The destructive interference between emissions induced by successive rescatterings is implemented through a probabilistic formulation~\cite{Zapp:2008af,Zapp:2011ya} of the QCD analogue of the LPM effect~\cite{Baier:1996sk,Zakharov:1997uu,Wiedemann:2000za}.
A radiated gluon is considered ``formed'' when its transverse separation from the emitting parton, $\sim \tau k_\perp/\omega$, becomes comparable to its transverse wavelength, $\sim 1/k_\perp$, where $\omega$ is the energy of the radiated gluon.
Rescatterings occurring within this time interval act coherently and contribute to a single candidate gluon emission, with their transverse momenta added vectorially.
After the set of coherently contributing rescatterings has been determined iteratively, the candidate emission is accepted with a probability inversely proportional to the number of rescatterings in this set.

In addition to modifying the radiation pattern of the shower, elastic scatterings with medium partons cause these medium partons to recoil, carrying away energy and momentum from the jet.
{\jewel{}} only simulates the perturbative QCD evolution of the jet and its interactions with the medium, but does not simulate the full evolution of the medium.
The recoiling medium partons (scattering centers) can be explicitly traced and included in the event record, allowing them to contribute to jet–medium correlations and energy flow, especially at large angles.
This ``recoil on'' option will be the default in our studies as it is necessary for momentum conservation.
With this setting, {\jewel{}} outputs the four-momenta of the recoil partons before they interacted with the shower, as well as after their interaction with the jet, which is essential to properly subtract the initial thermal momenta of the medium partons.
We perform the subtraction of the initial momenta of the recoil partons using the constituent-subtraction procedure~\cite{Berta:2014eza}, as outlined in ref.~\cite{Milhano:2022kzx}.
The recoil partons are assumed to be neighbors of their scattering partner and inserted in the existing color string, which is later passed to {\pythia{}} for hadronization.

Finally, {\jewel{}} can be interfaced with any medium model that specifies the phase-space density of scattering centers at each point in spacetime.
We use its default configuration in which the Bjorken model is employed, capturing the decrease of medium density with time and distance from the scattering center.
In this case, the medium is described by a boost-invariant longitudinal expansion of an ideal quark–gluon gas characterized by the initial temperature $T_i$ and initial proper time $\tau_i$ at which the hydrodynamic evolution sets in.
We fix the initial temperature of the medium to $T_i = 0.55$ GeV by requiring consistency with the observed nuclear modification factor, $R_{\rm AA} \approx 0.4$–$0.5$, in the transverse-momentum range $100 < p_T < 120$ GeV and $R=0.3$ for $0-10\%$ centrality.
For the switching temperature below which jet--medium interactions cease, we use the default $T_c=0.17\,{\rm GeV}$.

The transverse profile of the medium is chosen such that the energy density is proportional to the density of wounded nucleons in the transverse plane, which is calculated using a Glauber model~\cite{Miller:2007ri}.
The initial temperature $T_i$ is related to the initial energy density $\epsilon_i$ via $\epsilon_i \propto T_i^4$, and the energy density at the initial time $\tau_i$ is given by
\begin{equation}
    \epsilon(x,y,b,\tau_i)
    =
    \epsilon_i
    \frac{n_{\rm part}(x,y,b)}
    {\langle n_{\rm part} \rangle (b=0)} \, .
\end{equation}
Here $b$ denotes the impact parameter of the colliding nuclei, and $n_{\rm part}(x,y,b)$ the density of participating nucleons in the transverse $(x,y)$ plane.
The subsequent proper-time evolution of the energy density and temperature is governed by
\begin{equation}
    \epsilon(x,y,b,\tau)
    =
    \epsilon(x,y,b,\tau_i)
    \left(\frac{\tau}{\tau_i}\right)^{-4/3},
    \qquad
    T(x,y,b,\tau)
    \propto
    \epsilon^{1/4}(x,y,b,\tau_i)
    \left(\frac{\tau}{\tau_i}\right)^{-1/3},
\end{equation}
with particle density $n(x,y,b,\tau) \propto T^3(x,y,b,\tau)$.

\section{Resolved Energy Correlators as Tools for Model Discrimination}
\label{sec:rencs}

Most analyses of energy correlators in heavy-ion collisions have focused on the two-point energy-energy correlator (EEC). However, recent studies have demonstrated the potential of higher-point correlators to probe the rich phenomenology of jet quenching and medium response. In particular, a study of the shape-dependent (resolved) 3-point energy-energy-energy correlator (EEEC) using the Hybrid Model revealed regions of correlator phase space that are especially sensitive to the excitations of jet-induced wakes~\cite{Bossi:2024qho}. Furthermore, ref.~\cite{Budhraja:2025ulx,Singh:2026qsa} showed that projected $N$-point energy correlators, in which the angular dependence is projected onto a single variable corresponding to the largest pairwise angular separation, exhibit enhanced sensitivity to medium-induced modifications for $N \ll 1$. Note that non-integer values of $N$ can be accessed through analytic continuation of projected energy correlators and have also attracted interest in pp collisions as probes of small-$x$ physics in jets~\cite{Chen:2022muj, Budhraja:2024tev}.

In this section, we extend a computationally efficient parametrization of energy correlators introduced in ref.~\cite{Alipour-fard:2024szj} to construct a family of fractional $N$-point energy correlators with multiple resolvable angular scales. We formulate these observables in terms of derivatives of cumulative distributions, which provides a natural prescription for analytic continuation in the correlator weights. We then examine their behavior in the Hybrid Model and JEWEL, investigating how the correlators' angular weights and the resolution of additional angular information affect their sensitivity to jet--medium interactions. These results motivate the quantitative comparison of discrimination power developed in secs.~\ref{sec:stats} and~\ref{sec:results}.

\subsection{New Parametrizations for Energy Correlators}

In \Reff{Alipour-fard:2024szj}, we introduced a new parametrization of projected $N$-point correlators that allows them to be evaluated at a computational cost comparable to that of the two-point correlator:
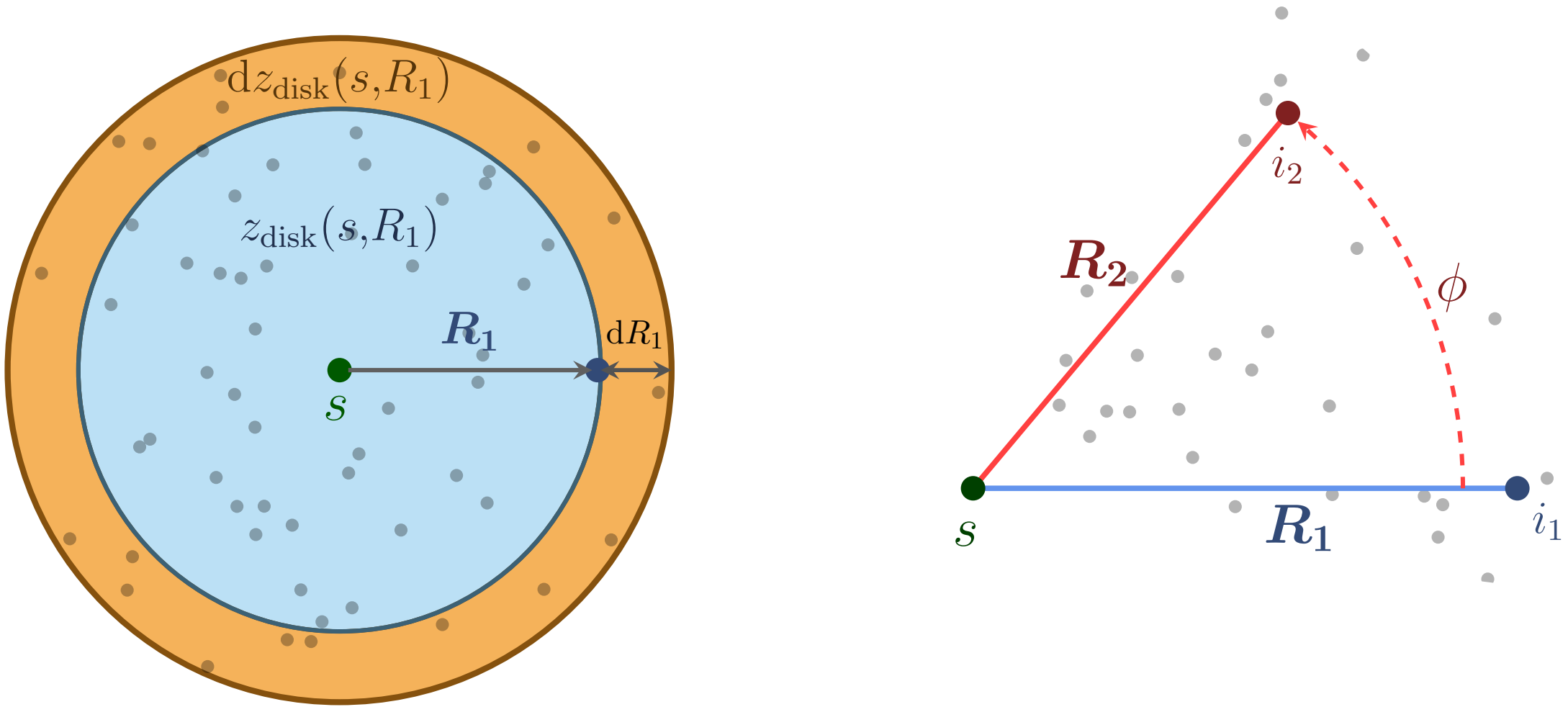
\begin{figure}[t]
    \centering
    \subfloat[]{
        \begin{tikzpicture}

% =:=:=:=:=:=:=:=:=:=:=:=:=:=:=:=:=:=:=
% Geometry
%   Inner radius:  R  = 2.4
%   Outer radius:  R' = 3.05
%   Arc solid region: 0 deg -> 70 deg  (280 deg sweep, gap at right)
%   Dotted extensions: +/- 0 deg beyond the ends
% =:=:=:=:=:=:=:=:=:=:=:=:=:=:=:=:=:=:=

% --- 1a. Filled annulus arc (solid region only) ---
\fill[annulusfill, opacity=0.72]
    (0,0) circle (3.05);
\fill[white, opacity=1.00]
    (0,0) circle (2.4);

% --- 1b. Filled interior disk ---
\fill[diskfill, opacity=0.50]
    (0,0) circle (2.4);

% --- 3a. Outer boundary arc (solid) ---
\draw[annulusfill!55!black, line width=0.55mm]
    (0,0) circle (3.05);

% --- 3b. Inner boundary arc of annulus (solid) ---
\draw[annulusfill!50!black, line width=0.40mm]
    (0,0) circle (2.4);

% --- 3c. Full boundary of interior disk ---
\draw[diskfill!50!black, line width=0.40mm]
    (0,0) circle (2.4);

% =:=:=:=:=:=:=:=:=:=:=:=:=:=:=:=:=:=:=
% Aux Particles  (on top)
% =:=:=:=:=:=:=:=:=:=:=:=:=:=:=:=:=:=:=
\foreach \i in {1,...,60}{
    \pgfmathsetmacro{\theta}{random(0, 360)}
    \pgfmathsetmacro{\r}{3pt * sqrt((rand+1)/2)}
    
    % Plot the point using polar coordinates
    \filldraw[black, opacity=0.3] (\theta:\r cm) circle (1.5pt);
}

% =:=:=:=:=:=:=:=:=:=:=:=:=:=:=:=:=:=:=
% Labels
% =:=:=:=:=:=:=:=:=:=:=:=:=:=:=:=:=:=:=

% Interior label: centered inside the disk
\node[font=\large, text=coli1!32!black, anchor=center]
    % at (-0.70, 1.00)
    at (0.0, 1.30)
    {$z_{\rm disk}(s,\!R_1)$};

% Annulus label: above-left, with curved arrow to the band
% \node[font=\large, text=annulusfill!35!black, anchor=south, align=center]
%     (annuluslabel) at (-1.20, 2.7)
%     {$\displaystyle\frac{\df z_{\rm disk}(s,\!R_1)}{\df R_1}\,\df R_1$};
% \draw[-{stealth}, annulusfill!50!black, line width=0.42mm]
%     (annuluslabel.east) to[out=0, in=70] (1.05, 2.45);

\node[font=\large, text=annulusfill!35!black, anchor=south, align=center]
    (annuluslabel) at (0.0, 2.32)
    {$\displaystyle\df z_{\rm disk}(s,\!R_1)$};

% =:=:=:=:=:=:=:=:=:=:=:=:=:=:=:=:=:=:=
% Particles  (on top)
% =:=:=:=:=:=:=:=:=:=:=:=:=:=:=:=:=:=:=
\filldraw[color=colsp!70!black]
    (0, 0) circle (3pt)
    node[below, yshift=-3pt, xshift=-1pt, font=\Large]
    {\textcolor{colsp!70!black}{$s$}};
    
\filldraw[color=coli1!50!black] 
    (2.37, 0) circle (3pt) 
    node[below right, font=\large]
    {};

% =:=:=:=:=:=:=:=:=:=:=:=:=:=:=:=:=:=:=
% Radial R line and dR indicator
% =:=:=:=:=:=:=:=:=:=:=:=:=:=:=:=:=:=:=

% R arrow: from origin to inner edge
\draw[gray!75!black, line width=0.40mm, -{stealth}]
    (0.08, 0) -- (2.32, 0)
    node[pos=0.50, above, font=\large, text=black, yshift=1pt]
    {$\textcolor{coli1!50!black}{\boldsymbol{R_1}}$};

% dR double-headed arrow between inner and outer radius
\draw[gray!65!black, line width=0.38mm, {stealth}-{stealth}]
    (2.4, 0) -- (3.05, 0)
    node[midway, above, font=\normalsize, text=black,
         xshift=-0.2pt, yshift=1.5pt]
    {\scalebox{0.8}{$\df R_1$}};
 
\end{tikzpicture}
    \label{fig:enc-visualization-a}
    }
    \hfill
    \subfloat[]{
        \begin{tikzpicture}

% =:=:=:=:=:=:=:=:=:=:=:=:=:=:=:=:=:=:=
% Aux particles
% =:=:=:=:=:=:=:=:=:=:=:=:=:=:=:=:=:=:=
\begin{scope}
    \clip (-0.4,-0.2) -- (-10:5.4) arc (-10:60:5.4) -- cycle;
    
    % Everything drawn here is restricted inside the pie slice
    % \fill[blue!30] (-2,-2) rectangle (6,6);
    \foreach \i in {1,...,29}{
        \pgfmathsetmacro{\theta}{random(-10, 60)}
        \pgfmathsetmacro{\r}{5.4 * sqrt((rand+1)/2)}
        
        % Plot the point using polar coordinates
        \filldraw[black, opacity=0.3] (\theta:\r) circle (1.5pt);
    }
\end{scope}

% =:=:=:=:=:=:=:=:=:=:=:=:=:=:=:=:=:=:=
% Particle 1
% =:=:=:=:=:=:=:=:=:=:=:=:=:=:=:=:=:=:=
\draw[color=coli1, line width=0.5mm] 
    (0, 0) -- (0:5) coordinate (i1)
    node[pos=0.6, below, sloped, text=black,
         font=\Large]
        {\textcolor{coli1!50!black}{$\boldsymbol{R_1}$}};
    
% i1 node
\filldraw[color=coli1!50!black] 
    (i1) circle (3pt) 
    node[below right, font=\large]
    {\textcolor{coli1!50!black}{$i_1$}};

% =:=:=:=:=:=:=:=:=:=:=:=:=:=:=:=:=:=:=
% Particle 2
% =:=:=:=:=:=:=:=:=:=:=:=:=:=:=:=:=:=:=
\draw[color=coli2, line width=0.5mm]
    (0, 0) -- (50:4.5) coordinate (i2)
    node[pos=0.6, left, text=black, xshift=-4pt, font=\Large]
    {\textcolor{coli2!50!black}{$\boldsymbol{R_2}$}};

% phi_2 arc
\draw[-stealth, color=coli2, dashed, line width=0.4mm] 
    (0:4.5) 
    arc [start angle=0, end angle=48.5, radius=4.5]
    node[pos=0.5, right, text=black, font=\Large]
    {\textcolor{coli2!50!black}{$\phi$}};

% i2 node
\filldraw[coli2!50!black] 
    (i2) circle (3pt)
    node[below, yshift=-5pt, font=\large]
    {\textcolor{coli2!50!black}{$i_2$}};

% % =:=:=:=:=:=:=:=:=:=:=:=:=:=:=:=:=:=:=
% % Particle 3
% % =:=:=:=:=:=:=:=:=:=:=:=:=:=:=:=:=:=:=
% \draw[color=coli3, line width=0.5mm]
%     (0, 0) -- (30:3) coordinate (i3)
%     node[pos=0.6, below, text=black, xshift=9pt, font=\Large]
%     {\textcolor{coli3!50!black}{$\boldsymbol{R_3}$}};

% % phi_3 arc
% \draw[-stealth, color=coli3, dashed, line width=0.4mm] 
%     (50:3.0) 
%     arc [start angle=50, end angle=32, radius=3.0]
%     node[pos=0.3, right, xshift=2pt, text=black, font=\large]
%     {\textcolor{coli3!50!black}{$-\phi_3$}};

% % i3 node
% \filldraw[color=coli3!50!black] 
%     (i3) circle (3pt)
%     node[below, yshift=-5pt, font=\large]
%     {\textcolor{coli3!50!black}{$i_3$}};

% 

% =:=:=:=:=:=:=:=:=:=:=:=:=:=:=:=:=:=:=
% Draw the central point s
% =:=:=:=:=:=:=:=:=:=:=:=:=:=:=:=:=:=:=
\filldraw[color=colsp!50!black]
    (0, 0) circle (3pt) 
    node[below, yshift=-5pt, xshift=-2pt, font=\Large]
    {\textcolor{colsp!50!black}{$s$}};

% =:=:=:=:=:=:=:=:=:=:=:=:=:=:=:=:=:=:=
% Draw ellipses to indicate missing points
% =:=:=:=:=:=:=:=:=:=:=:=:=:=:=:=:=:=:=
% \draw[gray, dotted, line width=0.4mm,
%       xshift=-0.00cm, yshift=0.50cm]
%       (55:3.6) 
%     arc[start angle=103, end angle=150, radius=4.]
%     node[pos=0.55, sloped, above,
%          xshift=0.1cm, yshift=0.2cm, text=black]
%         {$R_{N-1} < \cdots < R_2 < R_1$};

\end{tikzpicture}
        \vspace{30pt}
    \label{fig:enc-visualization-b}
    }
    \caption{
        Visualizations of tools used in the calculation of energy correlators presented in this work.
        (a) The cumulative projected energy correlator involves $z_{\rm disk}(s,R_1)$, the total momentum fraction carried by particles (small points) within the blue disk of radius $R_1$ centered on the special particle $s$. Differentiation with respect to $R_1$ isolates the energy in the orange annulus of thickness $\mathrm{d}R_1$.
        (b) The analytic continuation of the RE3C~\cite{Alipour-fard:2024szj}, in which a special particle and two particles \(i_1\) and \(i_2\) are resolved, depends on the two respective distances \(R_1\) and \(R_2\) as well as the azimuthal angle \(\phi\) between \(i_1\) and \(i_2\).
        Unlike \Reff{Alipour-fard:2024szj}, we do not require $R_1 > R_2$.
    }
    \label{fig:enc-visualization}
\end{figure}

\begin{align} \label{eq:penc-def}
    \frac{1}{\sigma}\frac{\df \sigma_N}{\df R_1}
    &= 
    \biggl\langle
        \sum_{\izero} z_{\izero} \!\!
        \sum_{i_1 \dots i_{N-1}}
       \!\! z_{i_1} \dots z_{i_{N-1}}
        \delta (
            R_1 
            \!-\! 
            \max_j\{R_{\izero,i_j}\}
        ) \!
    \biggr\rangle
    \equiv \text{PENC}(R_1) \,,
\end{align}
where the sums on $s$ and $i_1$ through $i_{N-1}$ run over all $M$ particles in the jet.
Here, $z_{i}= p_{T,i}/\sum_j p_{T,j}$ is the transverse momentum fraction carried by particle $i$ in the jet, and $R_{i_k,i_\ell} = \sqrt{(y_{i_k,i_\ell})^2 + (\varphi_{i_k,i_\ell})^2}$ 
is the angular separation between particles $i_k$ and $i_\ell$ in the rapidity-azimuth \((y,\varphi)\) plane.
The angular brackets in eq.~\eqref{eq:penc-def} indicate an expectation value over a sample of many jets.
The key difference with the standard projected energy correlator~\cite{Chen:2020vvp} is that for a given value of \izero, only the \(N-1\) distances \(R_{s,i_j}\) to the special particle \izero{} need to be computed, rather than all \(\binom{N}{2}\) pairwise distances.

The new parametrization of \Eq{penc-def} produces a PENC which differs only slightly in the collinear limit from standard projected correlators,%
\footnote{\label{footnote:proj_from_cumu}
    At a theoretical level, differences between the two begin with the next-to-next-to-leading logarithms of \(R_1\) \cite{Alipour-fard:2024szj}.
}
 but it is the reason for the dramatic speed-up in evaluating the PENC on data~\cite{Alipour-fard:2024szj}.
This speed-up can be seen more easily through the cumulative distribution\footnote{
    To reproduce \Eq{penc-def} from \Eq{penc-cml}, insert the expression for \(z_\text{disk}\) in \Eq{zdisk-def}. This yields \(\Sigma_N = \sum_s z_s \,\, \prod_{j = 1}^{N-1} \sum_{i_j} z_{i_j} \Theta(R_{i_j,\izero}< R_1)\).
    Taking a derivative of $\Sigma_N$ with respect to \(R_1\) and applying Leibniz's rule yields \(N-1\) terms, one for each \(i\), with a delta function \(\delta\big(R_{i, \izero} - R_1\big)\).
    Since the other \(i_j\) are restricted by the Heaviside function \(\Theta(R_{i_j, \izero} < R_1)\), they satisfy \(R_{i_j,\izero} < R_{i,\izero}\).
    Combining these terms yields \Eq{penc-def}.
    The \(N-1\) terms from Leibniz's rule account for the fact that any of the \(i_j\) could be the one for which \(R_1 = \max_j\{R_{\izero,i_j}\}\) in \Eq{penc-def}.
}

\begin{align} \label{eq:penc-cml}
\Sigma_N(R_1)
&= \frac{1}{\sigma}\int_0^{R_1} dR_1'\,
\frac{d\sigma_N}{dR_1'} \notag \\
&= \biggl\langle
\sum_s z_s
\sum_{i_1,\ldots,i_{N-1}}
z_{i_1}\cdots z_{i_{N-1}}
\Theta\biggl(R_1-\max_j\{R_{s,i_j}\}\biggr)
\biggr\rangle \notag \\
&= \biggl\langle
\sum_s z_s
\sum_{i_1,\ldots,i_{N-1}}
\prod_{j=1}^{N-1}
z_{i_j}\Theta(R_1-R_{s,i_j})
\biggr\rangle \notag \\
&= \biggl\langle
\sum_s z_s
\biggl[
\sum_i z_i\,\Theta(R_1-R_{s,i})
\biggr]^{N-1}
\biggr\rangle \notag \\
&= \biggl\langle
\sum_s z_s \,
[z_{\mathrm{disk}}(s,R_1)]^{N-1}
\biggr\rangle.
\end{align}
Here, as visualized in \Fig{enc-visualization-a}, $z_{\rm disk}(\izero,R_1)$ denotes the total transverse momentum fraction of all particles within a radius $R_1$ of the special particle \izero, 
\begin{equation}
    \label{eq:zdisk-def}
    z_\text{disk}(\izero, R_1)
    =
    \sum_{i} z_i \,\, \Theta(R_{i, \izero} < R_1).
\end{equation}
The cumulative representation in \Eq{penc-cml} substantially reduces the computational cost of evaluating higher-point energy correlators.
For a jet with $M$ constituents, direct evaluation of the $N$-point correlator in \Eq{penc-def} involves $M^N$ particle tuples, yielding a computational complexity of $\mathcal{O}(M^N)$. In contrast, \Eq{penc-cml} requires only the transverse momentum fraction $z_{\rm disk}(s,R_1)$ within a disk centered on each special particle $s$. For a fixed angular scale $R_1$, this can be evaluated in $\mathcal{O}(M^2)$ time, while the full distribution (with sorted angular distances) can be constructed in $\mathcal{O}(M^2\log M)$ time using the algorithm of \Reff{Alipour-fard:2024szj}. Thus, the computational cost is comparable to that of the two-point correlator and independent of $N$, making higher-point projected correlators computationally tractable even in the high-multiplicity environments of heavy-ion collisions. Furthermore, since $N$ enters \Eq{penc-cml} only through the exponent $N-1$, the cumulative distribution remains well-defined for non-integer $N$, and the same computational procedure applies. The differential PENC in \Eq{penc-def} can be recovered by taking the derivative of the cumulative distribution in \Eq{penc-cml} with respect to $R_1$.

\subsection{Generalizing Resolved Energy Correlators}

We now extend this construction to resolved $N$-point energy correlators with multiple resolved angular scales, which retain additional information about the angular distribution of particles within a jet. In \Reff{Alipour-fard:2024szj}, resolved 3-point energy correlators (RE3Cs) were introduced to characterize the angular configuration of triplets of particles within jets. In this parametrization, the three particles consist of a special particle and two additional particles, whose angular separations from the special particle are $R_1$ and $R_2$. Here, we consider a generalization of this parametrization in which the two resolved distances $R_1$ and $R_2$ are independently weighted. We define the generalized resolved $3$-point energy correlator as 
\begin{align} 
    \label{eq:double_projected}
    {\rm RENC}&_{(\nu_1, \nu_2)}(R_1, R_2) = \frac{1}{\sigma} 
    \frac{\df \si_{(\nu_1, \nu_2)}}{\df R_1\, \df R_2} \notag \\
    &= 
    \biggl\langle \sum_{\izero} z_{\izero} 
    \sum_{i_1 \dots i_{\nu_1}}
    z_{i_1} \dots z_{i_{\nu_1}} 
    \delta(R_1 \!-\! \max\{R_{\izero,i_k}\}) 
    \sum_{j_1 \dots j_{\nu_2}}
    z_{j_1} \dots z_{j_{\nu_2}} 
    \delta (R_2 - \max\{R_{\izero,j_k}\}) \biggr\rangle.
\end{align}
%%%
By construction, this is effectively an $N=(1+\nu_1 + \nu_2)$-point correlator, with $R_1$ and $R_2$ independently resolving two angular separations from the special particle $s$. For $\nu_1=\nu_2=1$, and after requiring that $R_2 < R_1$, this reduces to the RE3C observable introduced in \Reff{Alipour-fard:2024szj}.
For $\nu_1 \neq \nu_2$, there is no $R_1 \leftrightarrow R_2$ symmetry and thus no reason to impose $R_1 > R_2$.
Indeed, adding $\Theta(R_1>R_2)$ would invalidate the sum rule that the integral of \Eq{double_projected} over $R_1$ and $R_2$ yields 1, which follows directly from $\sum_s z_s = 1$ and $z_{\rm disk}(s,R_1 \to \infty) = 1$.
Similarly, integrating the generalized RE3C over $R_2$ gives the $(1\!+\!\nu_1)$-point projected correlator.

We will also consider the angle $\phi$ 
between the particles in the $(y,\varphi)$ plane centered on the special particle that attain the respective maxima in \Eq{double_projected}, see \Fig{enc-visualization-b},
\begin{align} 
    \label{eq:double_projected_phi}
    &{\rm RENC}_{(\nu_1, \nu_2)}(R_1, R_2, \phi) 
    = \frac{1}{\sigma} 
    \frac{\df \si_{(\nu_1, \nu_2)}}{\df R_1\, \df R_2\, \df \phi}  \\
    &= 
    \biggl\langle \sum_{\izero} z_{\izero} 
    \!\sum_{i_1 \dots i_{\nu_1}}\!
    z_{i_1} \dots z_{i_{\nu_1}} 
    \delta(R_1 \!-\! \max\{R_{\izero,i_k}\}) 
    \!\sum_{j_1 \dots j_{\nu_2}}\!
    z_{j_1} \dots z_{j_{\nu_2}} 
    \delta (R_2 \!-\! \max\{R_{\izero,j_k}\}) 
    \delta \bigl(\phi \!-\! \phi_{i_k j_\ell}\bigr)
    \!\biggr\rangle,
    \nn 
\end{align}
where $k = \arg\max_{a = 1, \dots, \nu_1}\{R_{\izero,i_a}\}$ and $\ell = \arg\max_{b = 1, \dots, \nu_2}\{R_{\izero,j_b}\}$.
It should now be clear how this can be extended to higher-point resolved energy correlators.

While the formulation in \Eq{double_projected} uses a notation suitable for integer $\nu_1$ and $\nu_2$, analytic continuation is again possible.
This is straightforward when taking the cumulative distribution, with the sum over $i_1, \dots, i_{\nu_1}$ turning into $z_{\rm disk}(s,R_1)^{\nu_1}$, etc. 
We will later also consider the case in which $R_1$ and $R_2$ are integrated over, leaving only the $\phi$-dependence, and emphasize that this correlator still depends on the angular weights $\nu_1$ and $\nu_2$ because of the correlations between $R_i$ and $\phi$.
To ensure infrared and collinear (IRC) safety, we need to impose $\nu_1,\nu_2 > -1$ and $\nu_1+\nu_2>-1$.
Ignoring the $\phi$-dependence to keep the notation simple, this can be read off from the double cumulative distribution
\begin{align} 
    \Sigma_{(\nu_1,\nu_2)}(R_1, R_2)
    \!
    &=
    \!
    \frac{1}{\sigma} 
    \int_0^{R_1}
    \!\! 
    \df R_1'
    \int_0^{R_2}
    \!\! 
    \df R_2'
    \,
    \frac{\df^2 \si_{(\nu_1,\nu_2)}}{\df R_1'\,\df R_2'} 
    =
    \biggl\langle \sum_{\izero} z_{\izero} [z_{\rm disk}(\izero,R_1)]^{\nu_1} [z_{\rm disk}(\izero,R_2)]^{\nu_2}
    \biggr\rangle
    \,.
\end{align}
Collinear safety is ensured by the use of $z_{\rm disk}$, which automatically includes collinear splittings, and the linear power of $z_s$.
For soft safety we note that $z_{\rm disk}$ always includes the special particle, so soft safety is really about $z_s \to 0$ being well-behaved.
Ensuring this for both $R_1 < R_2$ and $R_1 > R_2$ leads to $\nu_1,\nu_2 > -1$ and $\nu_1+\nu_2>-1$.
Finally, we note that although these conditions ensure IRC safety, the sensitivity of the energy correlator to nonperturbative effects will grow as we approach the limiting cases $\nu_1=-1$, $\nu_2=-1$ or $\nu_1+\nu_2=-1$.
Indeed, the $N$-point projected correlator receives $(\Lambda_{\rm QCD}/Q)^N$ nonperturbative corrections for $N<1$~\cite{Budhraja:2024tev,Budhraja:2026pyi}.

\begin{figure}[t]
    \centering
    \begin{minipage}[]{.44\textwidth}
        \centering
        \vspace{20pt}
        \subfloat[]{
            \centering
            \includegraphics[width=\textwidth]{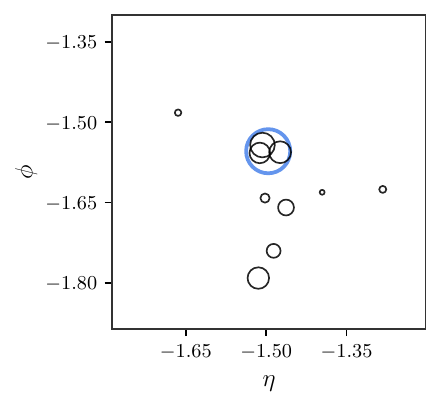}
            \label{fig:sample-jet-vis}
        }
    \end{minipage}
    \hspace{.04\textwidth}
    \begin{minipage}[t]{.44\textwidth}
        \centering
        \subfloat[]{
            \centering
            \includegraphics[width=\textwidth]{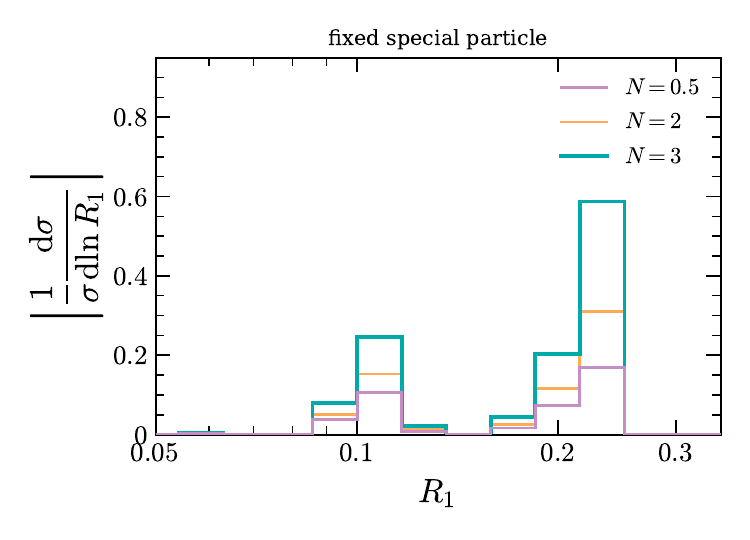}
            \label{fig:sample-jet-specialfix}
        }
        
        \subfloat[]{
            \centering
            \includegraphics[width=\textwidth]{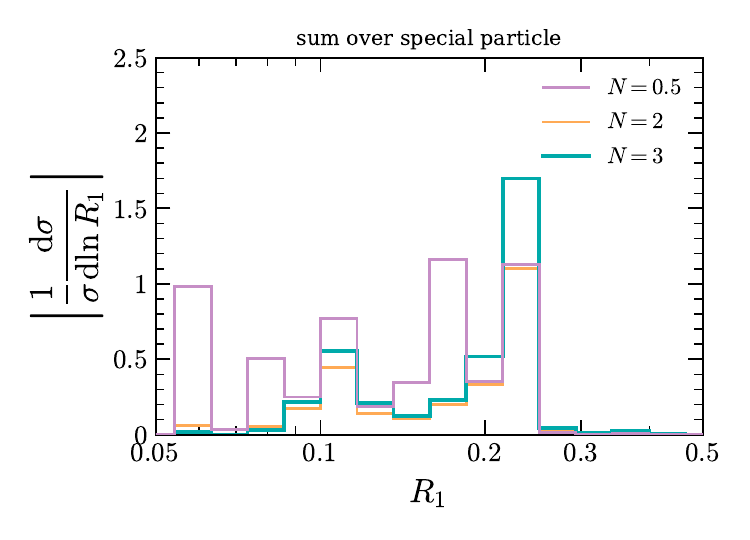}
            \label{fig:sample-jet-specialsum}
        }
    \end{minipage}
    \caption{
       The construction of the PENC illustrated for a single representative proton-proton jet obtained with \pythia~8.2.
       (a) A visualization of the jet constituents in the \((\eta,\varphi)\) plane, with the area of each circle proportional to the \(p_T\) of the corresponding particle and the hardest particle  shown in blue.
       (b) The PENC evaluated on this single jet with the hardest particle fixed as special particle (no sum on \(\izero\)).
       (c) The PENC evaluated on this jet, but now summing over all special particles.
    }
    \label{fig:sample-jet-projections}
\end{figure}

\subsection{Behavior of Fractional $N$-Point Projected Energy Correlators}
\label{sec:negative-weights}

\begin{figure}[t]
    \centering 
    	\includegraphics[width=0.325\textwidth]{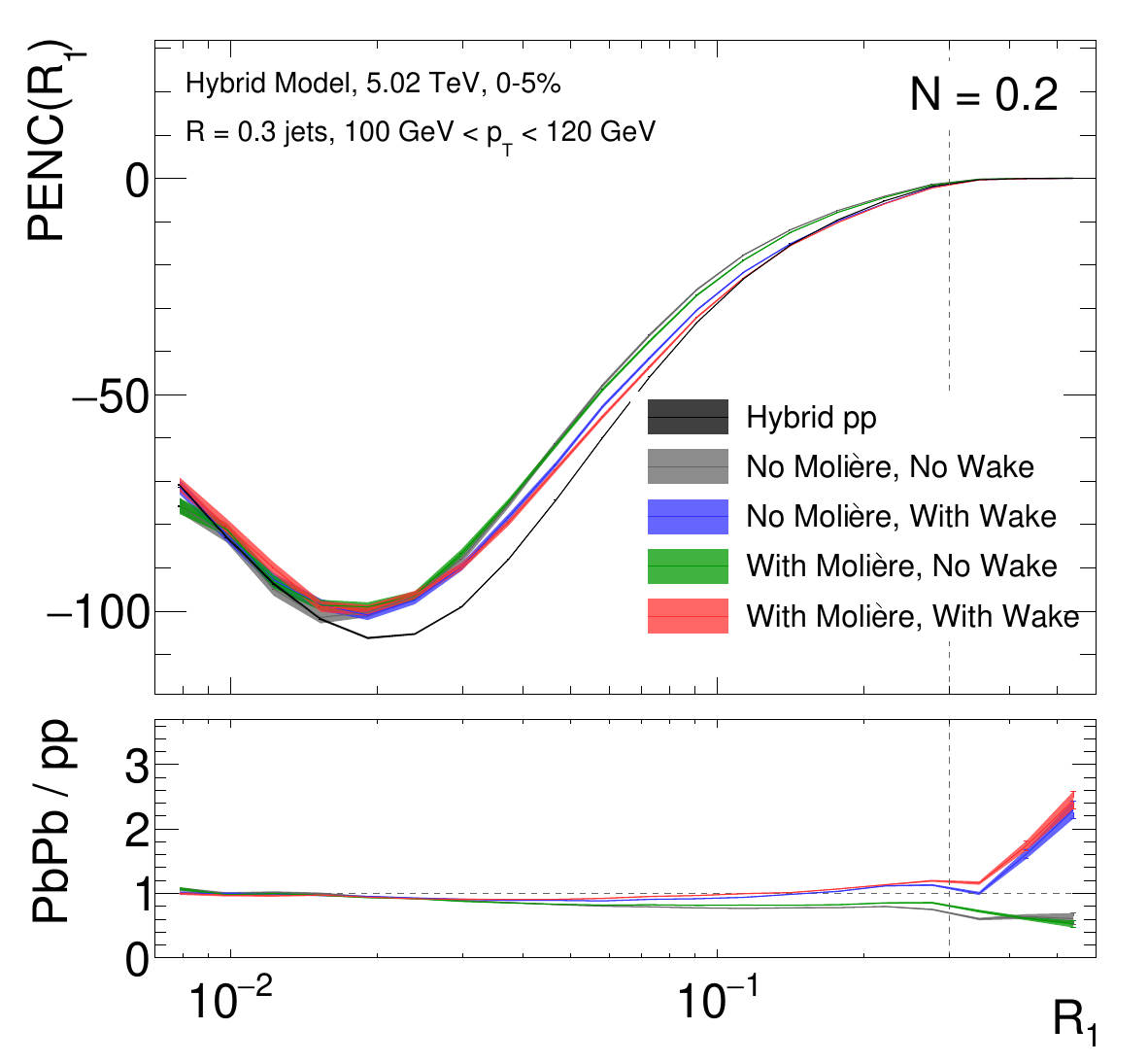}
    	\includegraphics[width=0.325\textwidth]{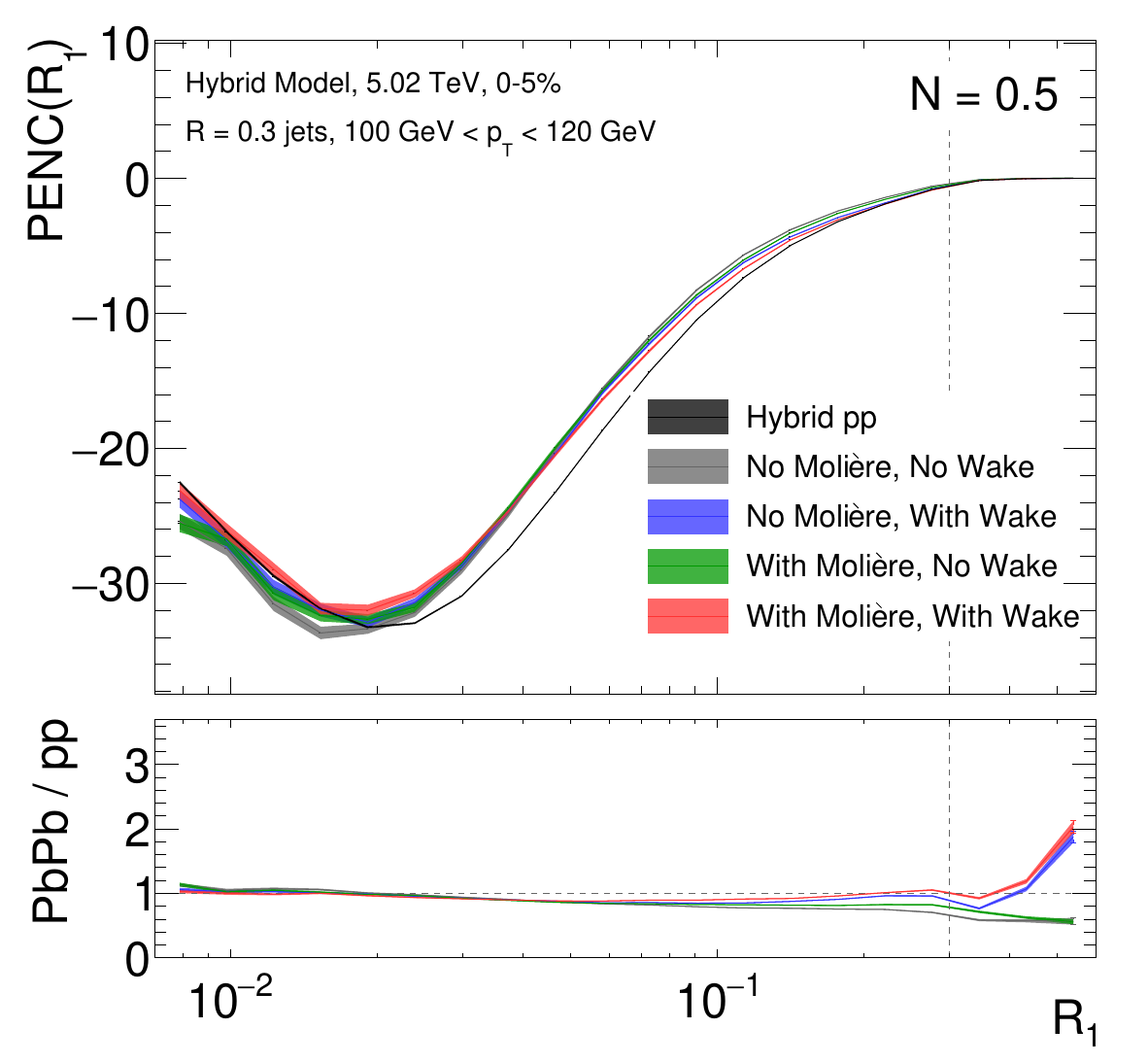}
    	\includegraphics[width=0.325\textwidth]{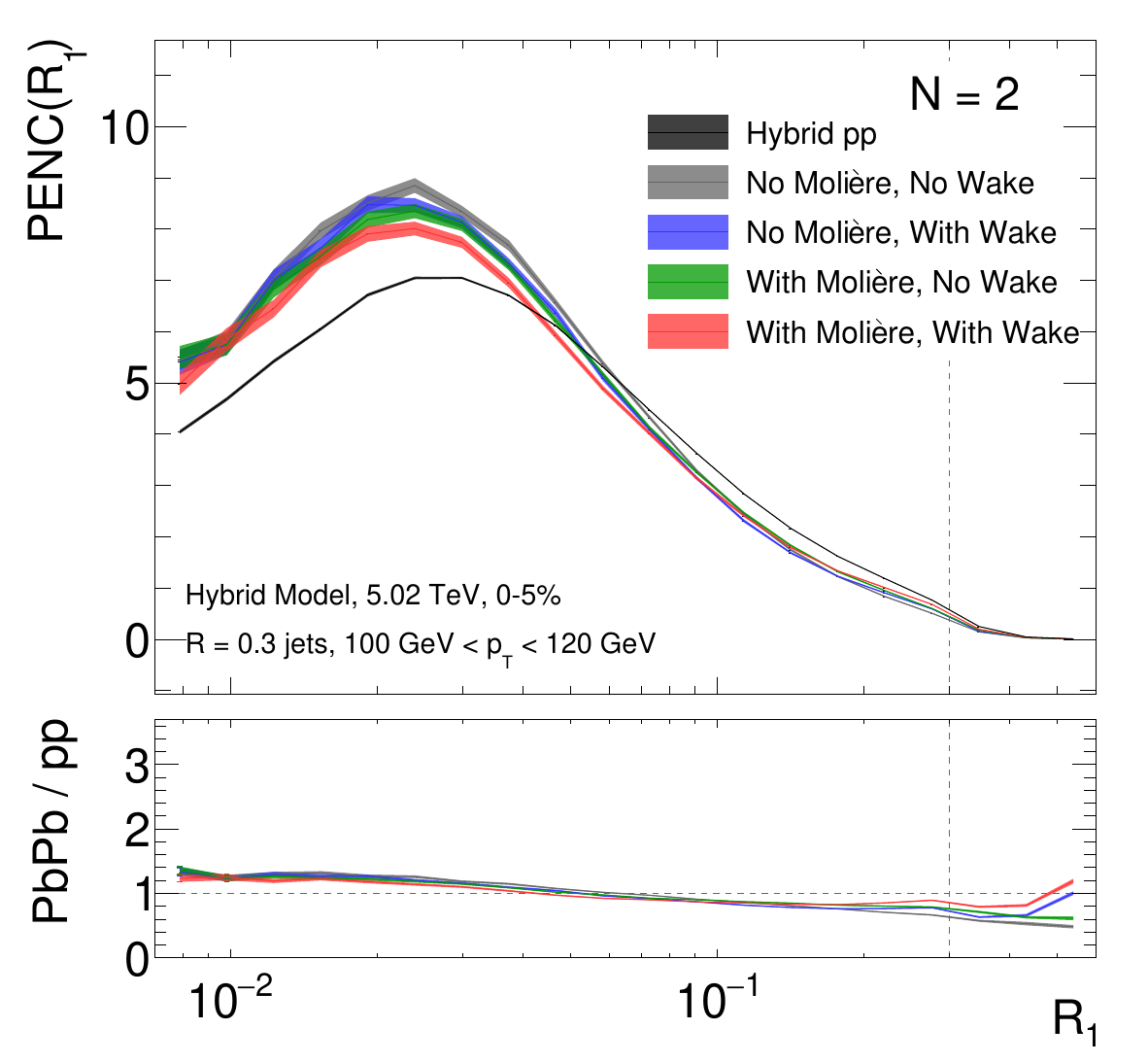}
    \\
    	\includegraphics[width=0.325\textwidth]{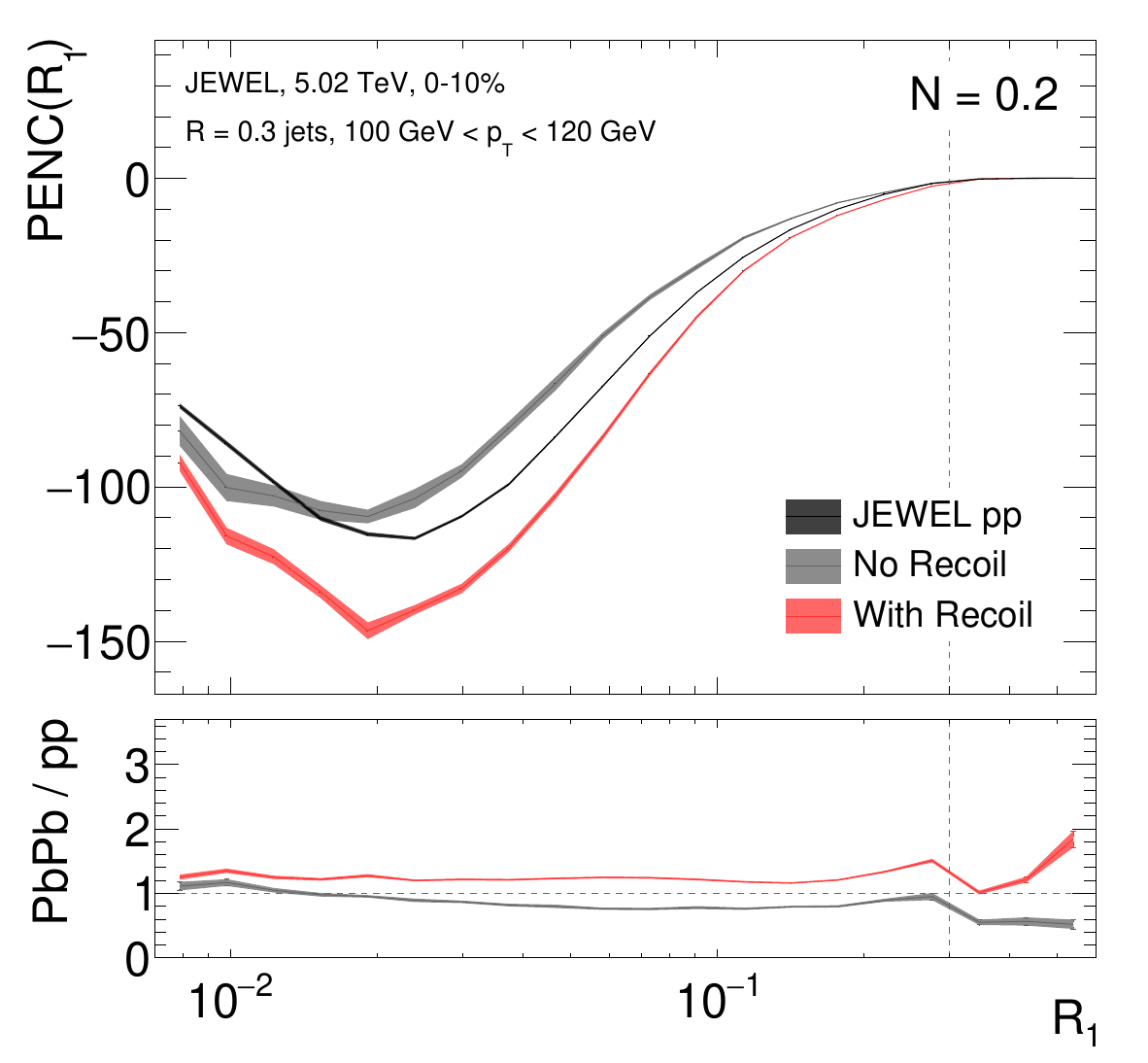}
    	\includegraphics[width=0.325\textwidth]{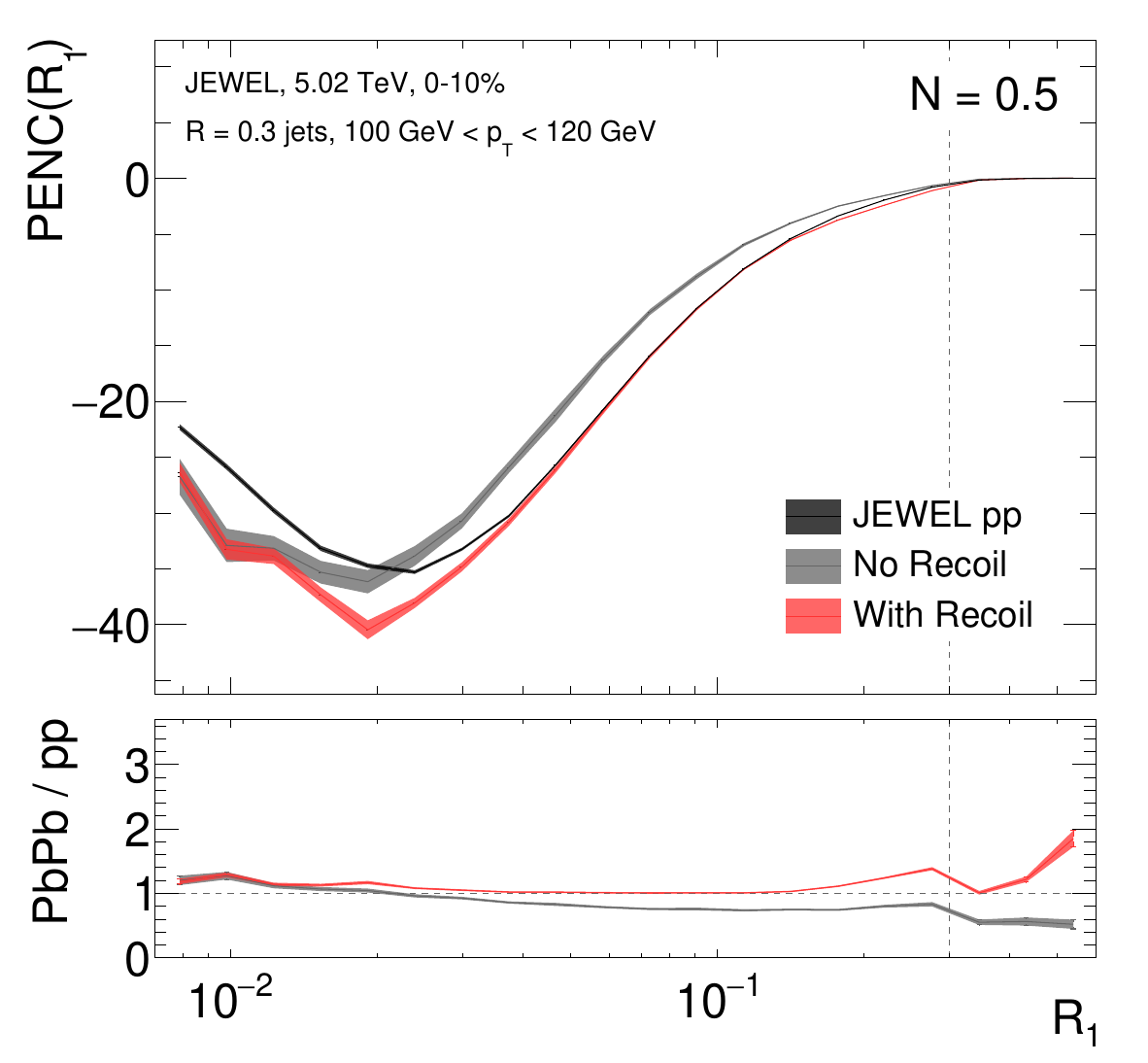}
    	\includegraphics[width=0.325\textwidth]{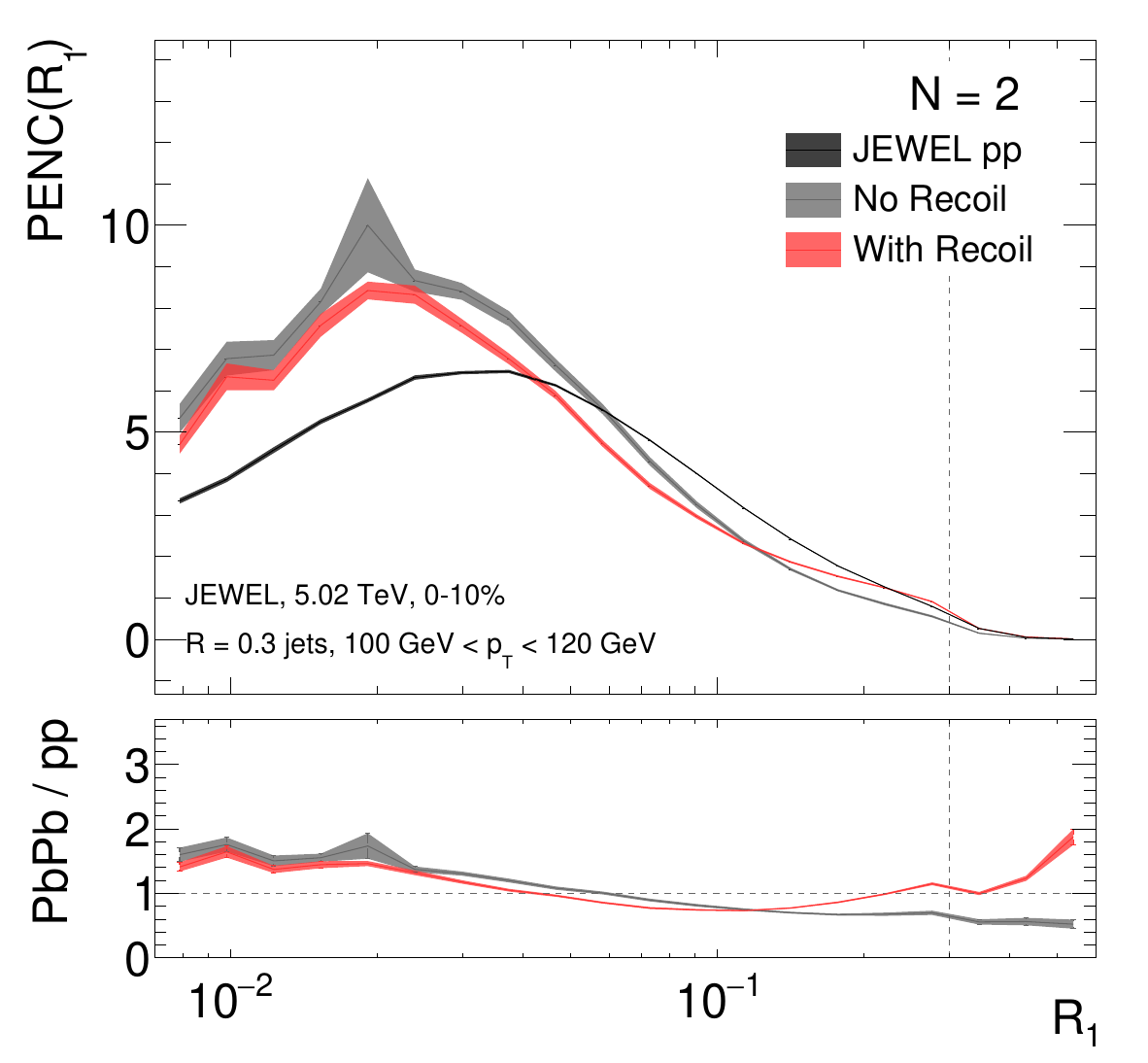}
    \caption{
        Projected $N$-point energy correlators (PENCs) as a function of $R_1$, for $R = 0.3$ jets with $100$ GeV $<p_{T,\mathrm{jet}}<120$ GeV and $|\eta_{\mathrm{jet}}|<1.9$.
        The columns correspond to $N=0.2$ (left), $0.5$ (middle), and $2$ (right).
        These PENCs were calculated in pp collisions using \textsc{Pythia} 8.2, in $0$--$5\%$ PbPb collisions using the Hybrid Model with/without Molière scattering and jet wakes (top panels), and in $0$--$10\%$ PbPb collisions using JEWEL with/without including recoils (bottom panels).
        The PbPb/pp ratios of PENC$(R_1)$ are also shown for the corresponding curves in each panel. The dotted vertical line is drawn at $R_1 = R_{\rm jet} = 0.3$.
}
    \label{fig:pencs}
\end{figure}

Having introduced PENCs and the resolved energy correlator observables, we turn to using Hybrid Model and JEWEL calculations to show how choices of $N$, $\nu_1$, and $\nu_2$ allow one to tune the sensitivity of these observables to medium-induced modifications of the internal structure of jets.
For all of the results that follow, jets are reconstructed using the anti-$k_t$ algorithm~\cite{Cacciari:2008gp} with radius $R=0.3$, and we select jets with $p_{T}\in [100,120]~\mathrm{GeV}$ and $|\eta|<1.9$~\cite{Cacciari:2011ma}.
Jet samples in pp collisions are generated using \textsc{Pythia}~8.2 for the Hybrid Model, with the settings of ref.~\cite{Bossi:2024qho}, and using JEWEL's
modified \textsc{Pythia}~6.4~\cite{Zapp:2013vla}. 
For the Hybrid Model, we consider $0$--$5\%$ central PbPb collisions and examine jet samples with/without jet-induced wakes and with/without Moli\`ere scatterings.
 For JEWEL, we examine samples of jets in 0-10\% central PbPb collisions with the recoiling medium partons included/excluded.
Unless otherwise stated, these same jet selections and samples are used in all results discussed below.

Before discussing the PENC distribution for an ensemble of jets, we illustrate its construction for a single jet in fig.~\ref{fig:sample-jet-projections}. Shown are the jet itself and the PENC for $N=0.5$, 2, and 3, calculated both with the most energetic particle as the special particle and with a sum over all choices for the special particle (since everyone is special). The large fluctuations shown here will average out over an ensemble of jets. While these histograms look qualitatively similar for $N=2$ and 3, there are substantial differences for $N=0.5$. Specifically, some bins in (c), but not in (b), are much higher for $N=0.5$ than for $N=2$ and 3. This highlights the soft sensitivity at $N=0.5$, with important contributions when the special particle is soft. 

We begin by examining the projected $N$-point correlators PENC$(R_1)$ in fig.~\ref{fig:pencs}, where the three columns correspond to $N=0.2$, $0.5$, and $2$.
The upper row shows Hybrid Model calculations with/without jet-induced wakes and Moli\`ere scattering, and the lower row shows JEWEL calculations with/without including the effects of the recoiling medium partons.
PbPb/pp ratios are also shown for the corresponding PENC curves in each panel.

The behavior at small $N$ can be understood directly from the cumulative representation in \Eq{penc-cml}.
For $0<N<1$, the factor $z_{\rm disk}^{N-1}$ gives greater relative weight to configurations of particles with small $z_{\rm disk}$, where $z_{\rm disk}$ is the fraction of the jet transverse momentum carried by particles within an angular distance $R_1$ of the special particle.
PENCs with $0 < N < 1$ are therefore more sensitive to configurations in which relatively little transverse momentum is carried by particles within the disk.
At the same time, since $z_{\rm disk}$ is a monotonically increasing function of $R_1$, the quantity $z_{\rm disk}^{N-1}$ decreases with $R_1$ when $N<1$.
Taking the derivative in \Eq{penc-cml} therefore gives a negative differential PENC away from the contact term at $R_1=0$.
The negative values of the distributions for $N < 1$ in fig.~\ref{fig:pencs} are thus a consequence of the analytic continuation to $N<1$, and should not be thought of as negative probabilities.

In heavy-ion jets, configurations with small $z_{\rm disk}$ can receive important contributions from the large number of soft particles associated with medium response.
This is visible in the Hybrid Model results in the top row of
fig.~\ref{fig:pencs}.
For $N=2$, the inclusion of soft hadrons originating from jet wakes only modestly modifies PENC$(R_1)$ at large $R_1$.
Focusing on the PbPb/pp ratios, the separation between the gray and green curves (without wakes) and the blue and red curves (with wakes) becomes larger for $N=0.5$ and even more so for $N=0.2$.
After fixing the inclusion/exclusion of wakes, turning Moli\`ere scatterings on or off produces only small modifications to the PENC.
 This behavior is consistent with the very different particle content generated by these two effects.
The wake adds \textit{many soft} hadrons correlated with each parton in the jet, whereas each rare Moli\`ere scattering adds only \textit{one additional (semi-)hard} quasiparticle from the medium into the reconstructed jet.
Lowering $N$ below 1 therefore preferentially enhances the contribution from the former.

The same qualitative trend is present in our JEWEL calculations, shown in the bottom row of fig.~\ref{fig:pencs}.
Including the recoiling medium partons after perturbative scatterings of jet partons off medium quasiparticles produces a larger change for $N<1$ than for $N=2$.
Although the recoiling partons in JEWEL and the wake hadrons in the Hybrid Model arise from different descriptions of the medium's response to the passage of a jet, in both cases the medium produces additional relatively soft, broadly distributed particles to which PENC$(R_1)$ is increasingly sensitive at smaller  $N$.
There is, however, an important difference between the two models in the $N\to0$ limit, which is mostly a normalization effect rather than a shape effect.
The sum rule constrains the total integral of the PENC to be 1, including the contact contribution at $R_1= 0$ (not shown in these plots), which for $N\to 0$ approaches the particle multiplicity.
Thus the difference in normalization between the plotted JEWEL and Hybrid curves at small $N$ is directly linked to differences in the number of particles contained in the reconstructed jets.
In JEWEL, keeping the recoiling medium partons introduces additional partons that subsequently hadronize and can substantially increase the multiplicity in the jet.
The Hybrid Model's wake likewise produces many soft hadrons, but with a multiplicity and momentum distribution set by the hydrodynamic response to the energy and momentum deposited by the jet.
Consequently, the two implementations generate different multiplicity distributions, which become particularly visible in the PENC as $N\to0$.

\subsection{Behavior of Fractional-Point Resolved Energy Correlators}

\begin{figure}[t]
    \centering 
    	\includegraphics[width=0.32\textwidth]{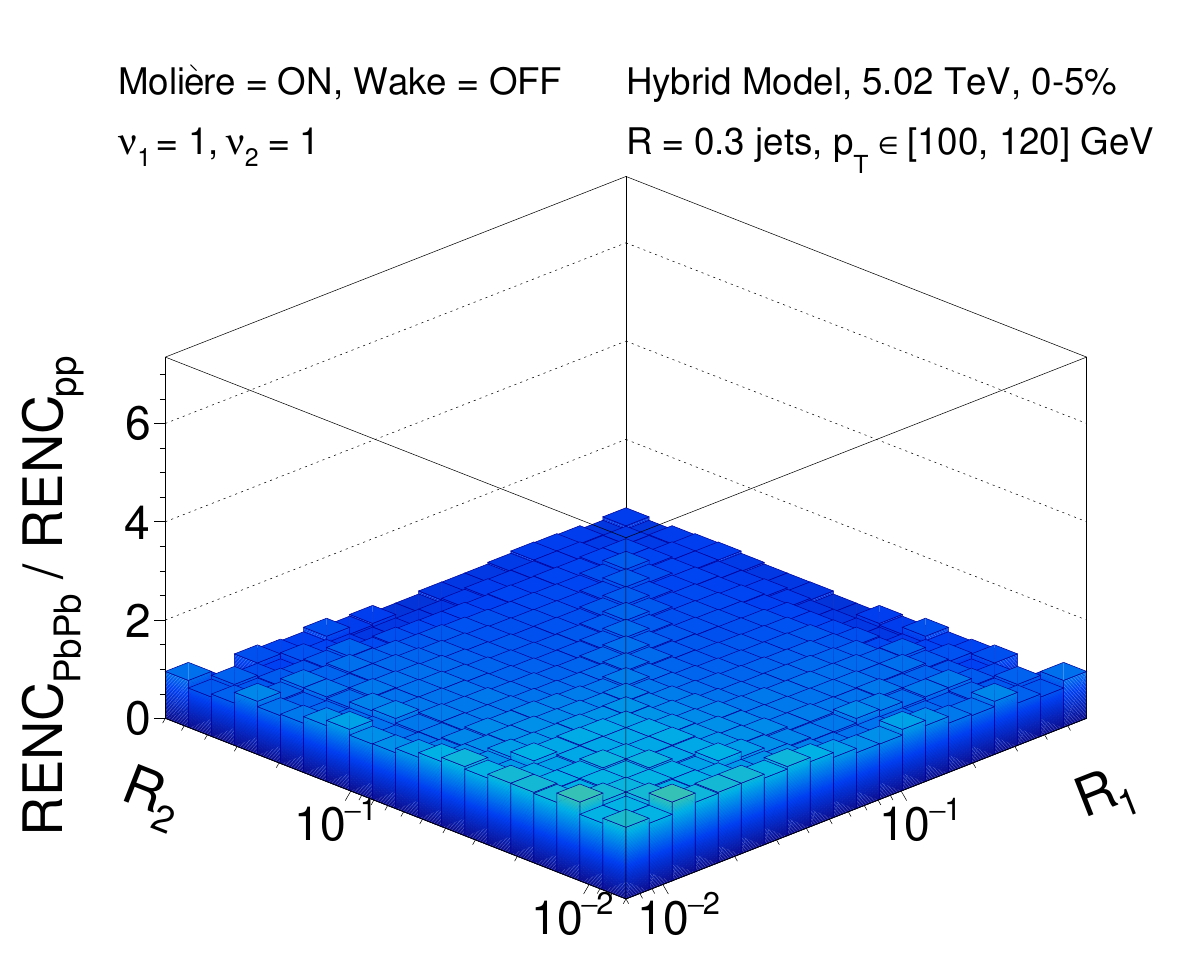}
    	\includegraphics[width=0.32\textwidth]{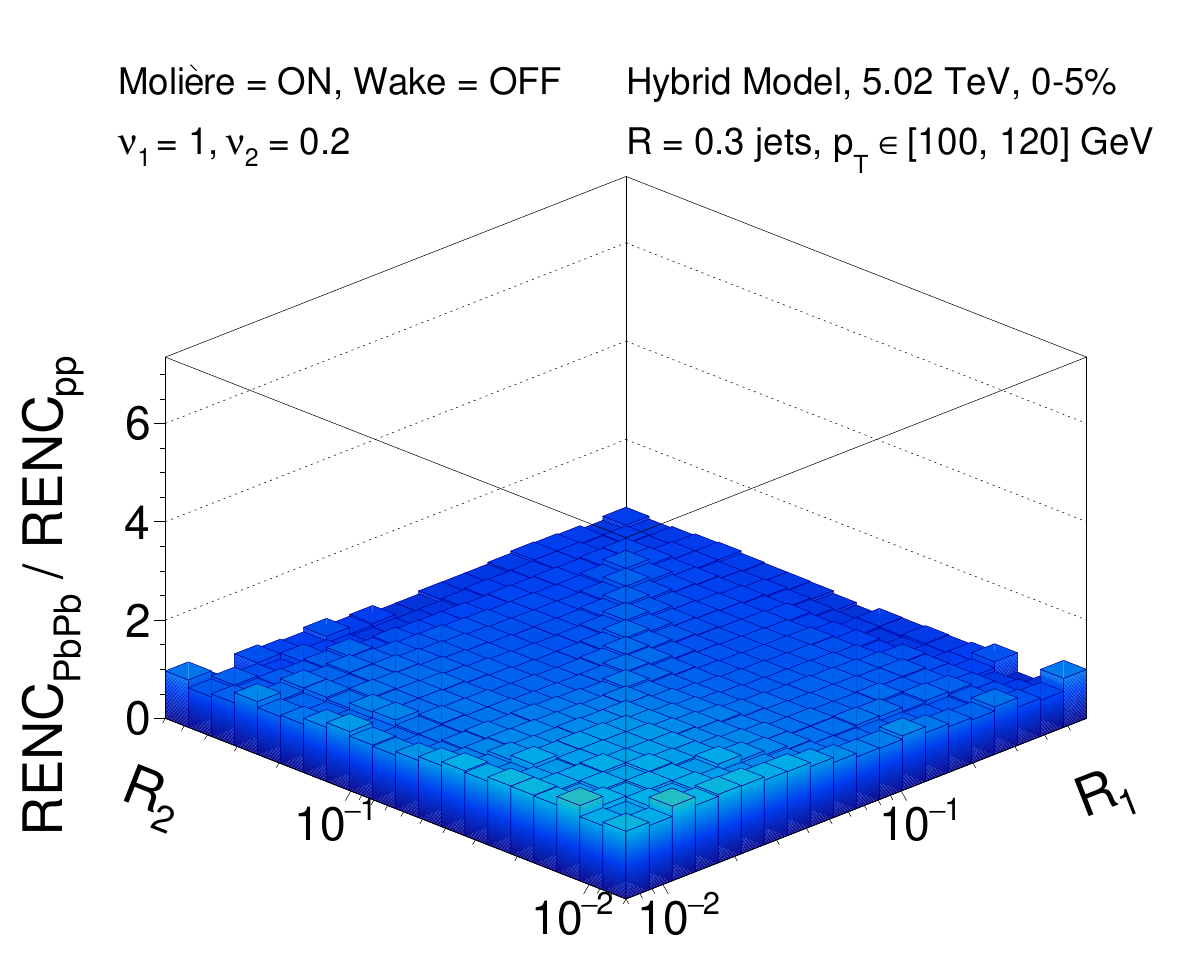}
    	\includegraphics[width=0.32\textwidth]{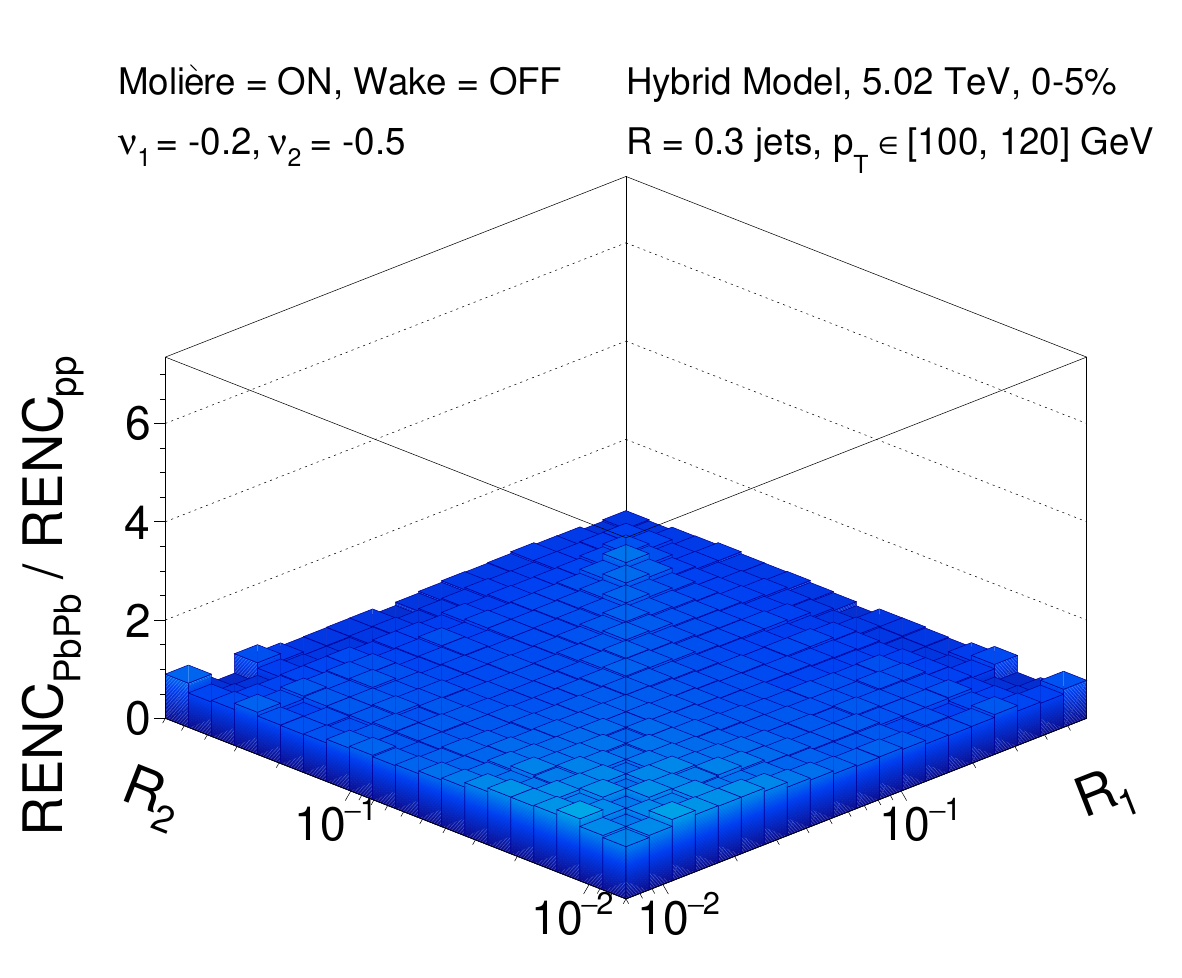}
    \\
    	\includegraphics[width=0.32\textwidth]{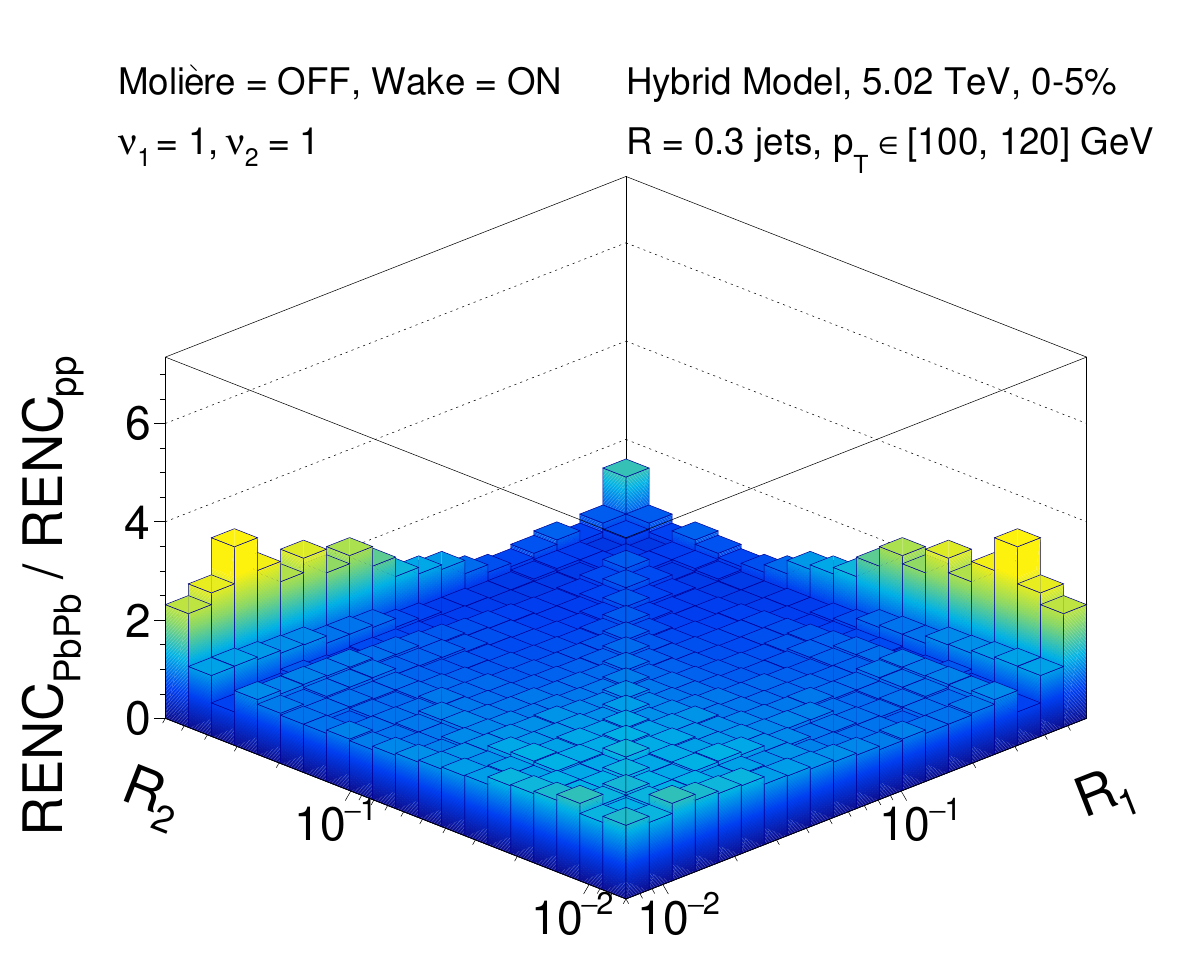}
    	\includegraphics[width=0.32\textwidth]{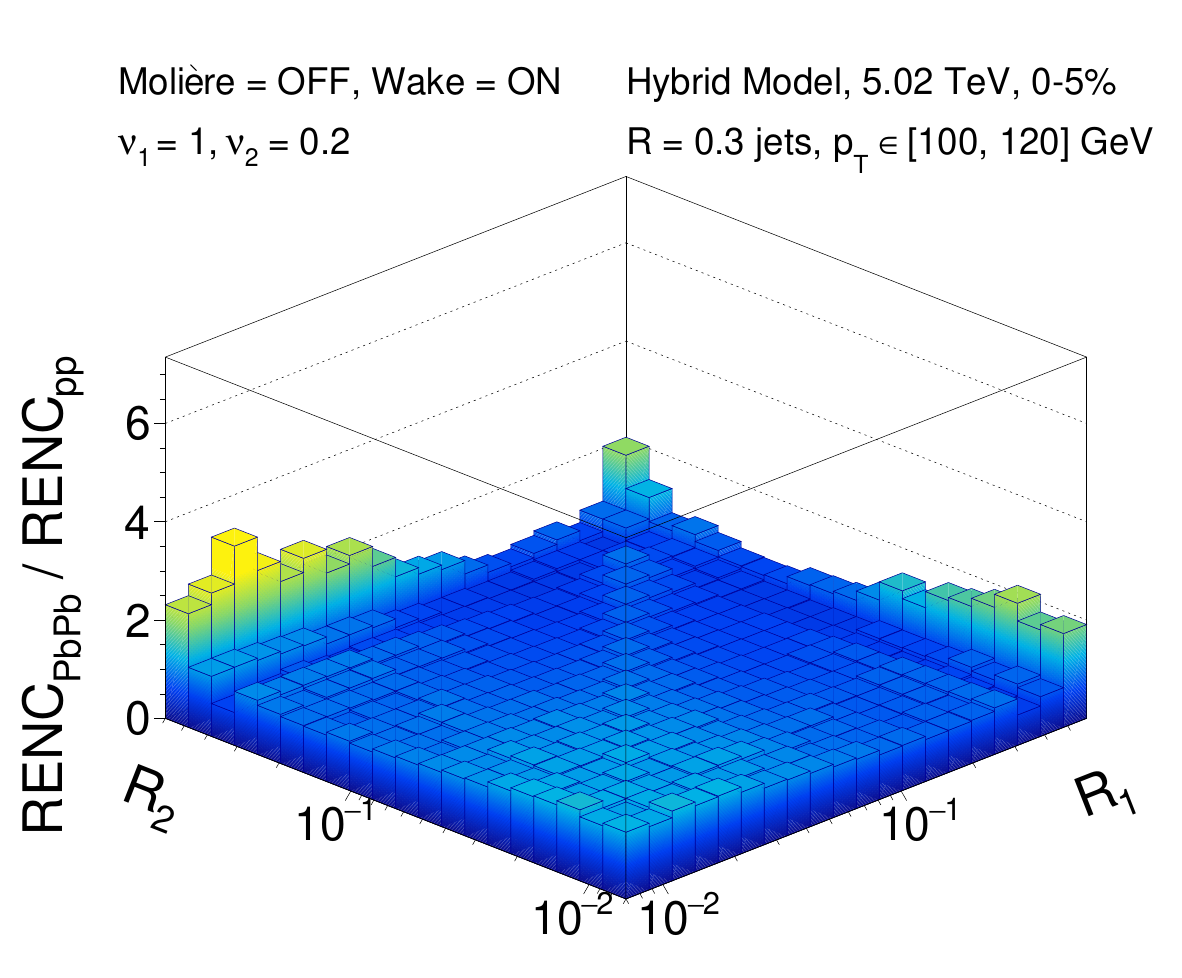}
    	\includegraphics[width=0.32\textwidth]{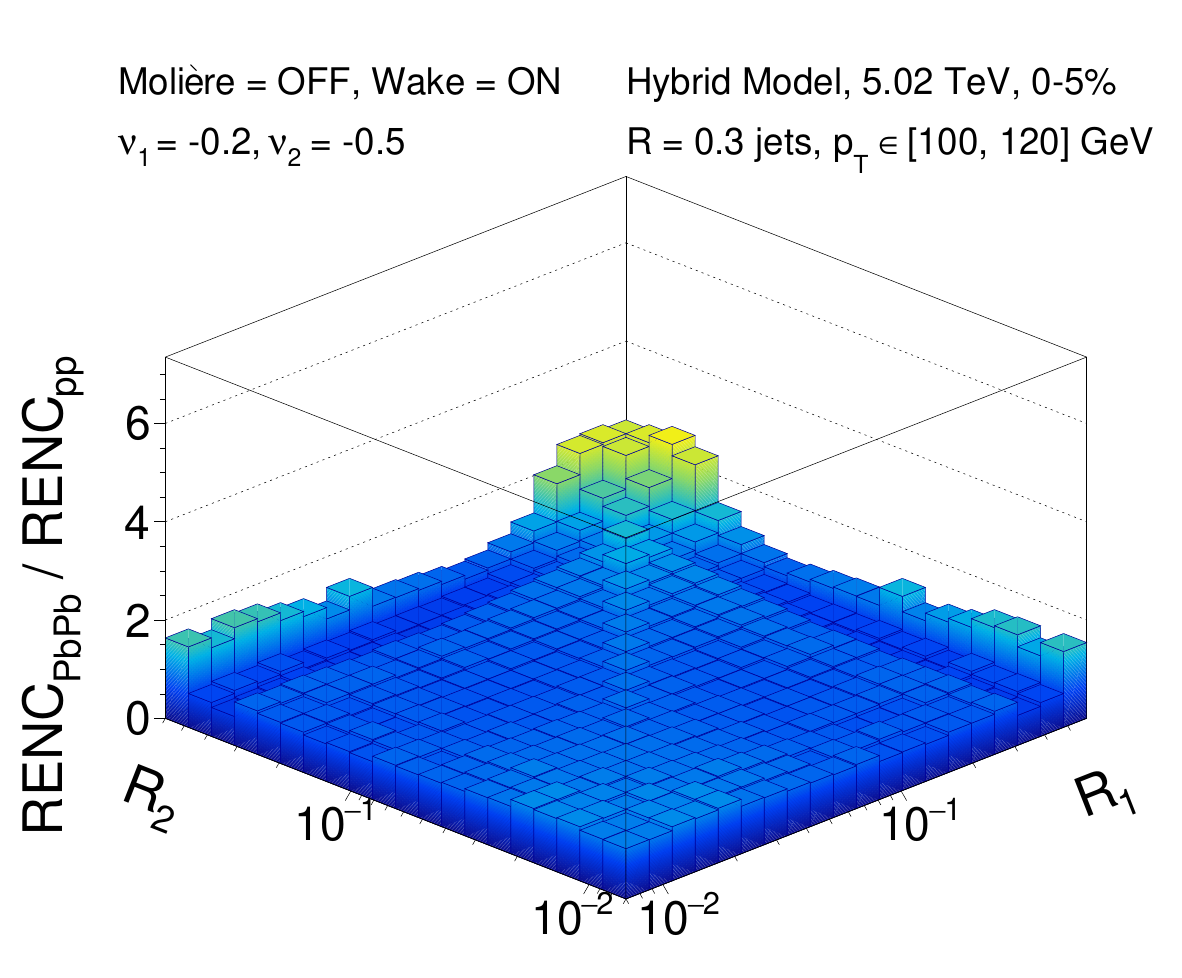}
    \\
    	\includegraphics[width=0.32\textwidth]{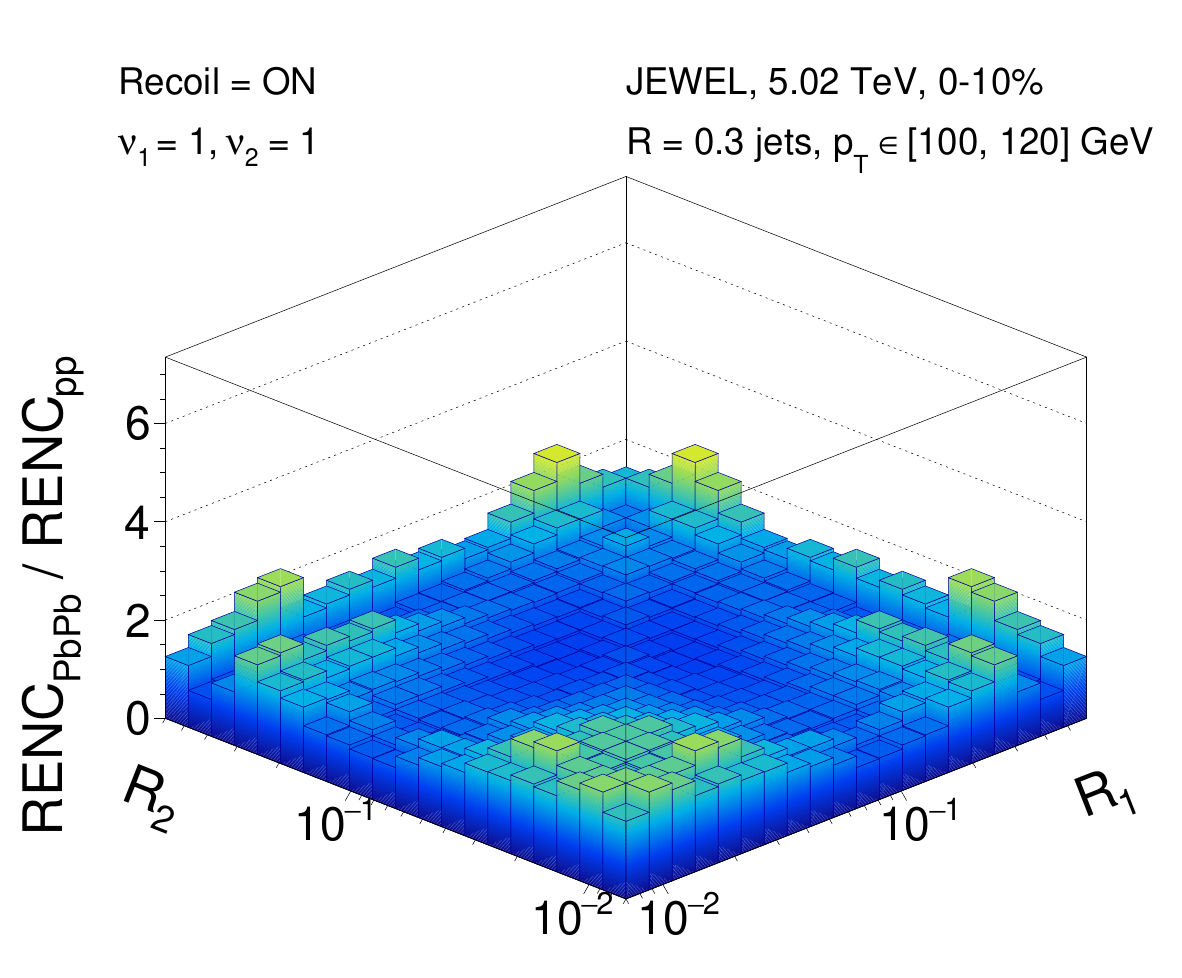}
    	\includegraphics[width=0.32\textwidth]{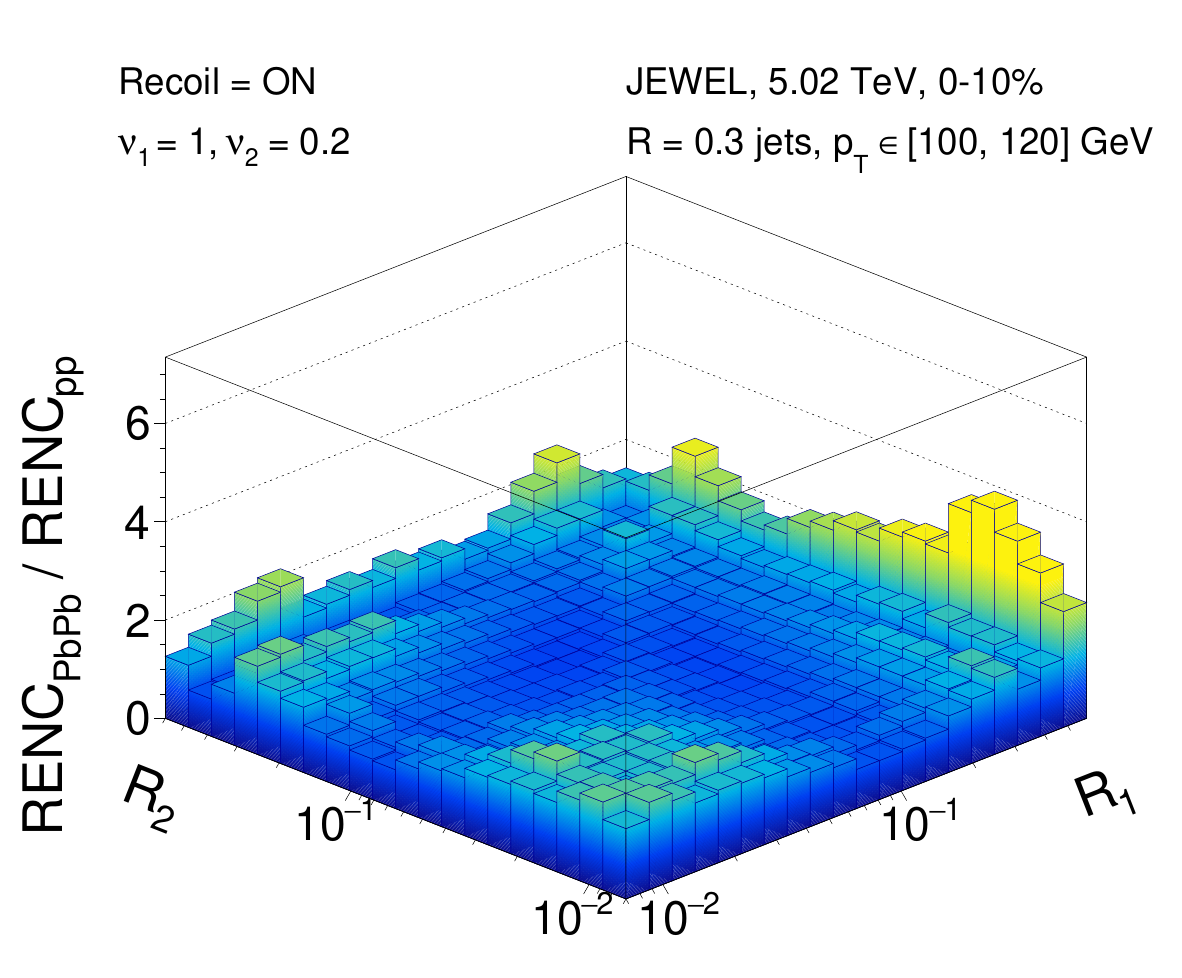}
    	\includegraphics[width=0.32\textwidth]{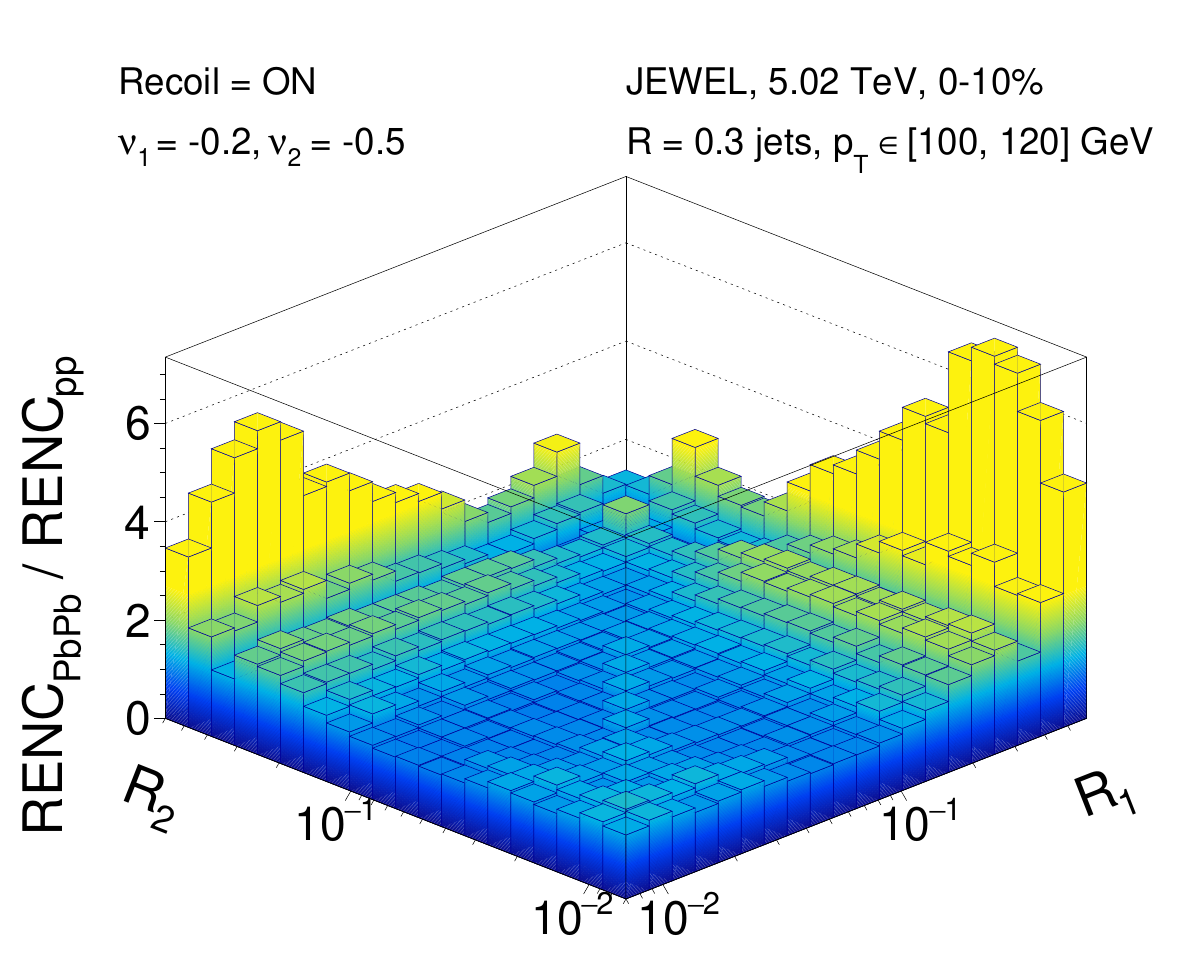}
    \caption{
        PbPb/pp ratios of resolved energy correlators (RENCs)  as a function of $R_1$ and $R_2$, for $R = 0.3$ jets with $p_{T,\mathrm{jet}}\in [100,120]~\mathrm{GeV}$ and $|\eta_{\mathrm{jet}}|<1.9$.
        The columns correspond to $(\nu_1, \nu_2)=(1, 1)$ (left), $(1, 0.2)$ (middle), and $(-0.2, -0.5)$ (right).
        These RENCs were calculated in pp collisions using \textsc{Pythia} 8.2 and $0$--$5\%$ PbPb collisions using the Hybrid Model with Molière scattering and without jet wakes (top), the Hybrid Model without Molière scattering and with jet wakes (middle), and JEWEL with recoils and $0$--$10\%$ centrality (bottom).
    }
    \label{fig:rencs}
\end{figure}

The projected correlator PENC$(R_1)$ in \Eq{penc-def} retains only a single angular scale $R_1$.
We can obtain a more differential picture by resolving two angular distances $R_1$ and $R_2$, using the generalized resolved energy correlators RENC$_{(\nu_1, \nu_2)}$ in \Eq{double_projected}.
In fig.~\ref{fig:rencs}, we plot ratios of PbPb RENCs to the corresponding pp distributions in the $(R_1,R_2)$ plane.
From left to right, the columns correspond to $(\nu_1,\nu_2)=(1,1)$, $(1,0.2)$, and $(-0.2,-0.5)$.
The first row shows the result for Hybrid Model calculations with Moli\`ere scatterings and without wakes, the second row Hybrid Model calculations with wakes and without Moli\`ere scatterings, and the third row JEWEL calculations with recoils.
A common feature of all the distributions is an enhancement of the plotted ratio when $R_1$ and $R_2$ are simultaneously small, accompanied by a suppression as we move away from this small-angle region.
This structure is expected from the selection bias induced by jet quenching.
At fixed reconstructed jet $p_T$, a sample of jets in PbPb collisions is biased towards those jets which lose the least amount of the energy to the plasma; these jets tend to possess a harder and more collimated distribution of particles than the selected sample of jets in pp collisions, as has been discussed in many previous analyses, see e.g.~refs.~\cite{Milhano:2015mng, Rajagopal:2016uip, Brewer:2017fqy, Du:2020pmp, Caucal:2021cfb, Brewer:2021hmh, Pablos:2022mrx, Hulcher:2026dht, Kudinoor:2026wcs}.
The result is an enhancement of correlations in which both resolved particles lie at small angles from the special particle, and a corresponding depletion of configurations involving particles at larger angles.
The effects of this selection bias are so large that they obscure a genuine broadening expected from large-angle Molière scattering~\cite{Hulcher:2026dht, Kudinoor:2026wcs}.
Thus, this selection bias results in a suppression of the PbPb RENC$(R_1, R_2)$ below the pp RENC$(R_1, R_2)$ at large $R_1$ or large $R_2$ in the top row.\footnote{The effects of this selection bias are reduced in oxygen-oxygen collisions, where the smaller QGP droplets lead to less parton energy loss than in PbPb collisions, allowing the large-angle broadening from Moli\`ere scattering to compete more effectively with the selection-bias-induced suppression~\cite{Kudinoor:2026wcs}.}

Jet-induced wakes produce a markedly different pattern.
In the second row of fig.~\ref{fig:rencs}, the suppression associated with the effects of jet-selection bias at intermediate angles is accompanied by a pronounced enhancement at large $R_1$ and $R_2$, reflecting the broad angular distribution of the soft hadrons produced by the wake.
Note that the largest values of $R_i$ shown here are $2R$, so they involve correlations of particles on opposite sides of the jet.
For smaller $\nu_1$ and $\nu_2$, the correlator gives increased relative weight to configurations in which little transverse momentum is carried by particles within the corresponding angular regions.
For example, when $(\nu_1,\nu_2)=(-0.2,-0.5)$, the enhancement is concentrated in the region in which both $R_1$ and $R_2$ are large. 
The evolution across the three choices of $(\nu_1,\nu_2)$ therefore shows that lowering $\nu_1$ and $\nu_2$ enhances sensitivity to soft, broad wakes.

Our JEWEL calculations in the third row of fig.~\ref{fig:rencs} exhibit a qualitatively different dependence on $\nu_1$ and $\nu_2$.
For $(\nu_1,\nu_2)=(1,1)$, the strongest enhancement occurs when $R_1$ and $R_2$ are simultaneously  large, while most of the remaining $(R_1,R_2)$ plane is suppressed relative to pp, aside from slight enhancements when one of the two angular distances is large and the other small.
A possible explanation is that the recoiling medium partons in JEWEL can carry substantially more transverse momentum than the soft hadrons produced by the Hybrid Model wake.
Configurations containing two large-angle recoil particles are therefore not strongly penalized by the linear energy weighting, allowing the large-$R_1$, large-$R_2$ corner to remain enhanced for $\nu_1=\nu_2=1$. When $\nu_1$ and $\nu_2$ are instead negative, the correlator preferentially weights configurations with little transverse momentum in the corresponding angular regions, relatively suppressing configurations containing two comparatively energetic large-angle recoils.
Thus, the differences between the middle and bottom rows of fig.~\ref{fig:rencs} reflect a difference not only in the angular distribution of the medium response between the Hybrid Model and JEWEL, but also in the typical transverse momenta carried by the particles that populate the large-angle region.

The comparison of figs.~\ref{fig:pencs} and~\ref{fig:rencs} highlights two features that we quantify using a novel discrimination measure, introduced in the following section.
First, lowering $N$, $\nu_1$, and $\nu_2$ enhances the sensitivity of PENC$(R_1)$ and RENC$(R_1,R_2)$ to the soft particles associated with medium response.
Second, resolving additional angular information reveals correlations that are lost when projecting onto a single angular scale.
The correlator in \Eq{double_projected_phi}, which additionally retains the relative angle $\phi$, allows us to test how much further discrimination is gained from the full angular information.

\section[Assessing Discrimination Performance]{Assessing Discrimination Performance \hfill \includegraphics[width=5ex]{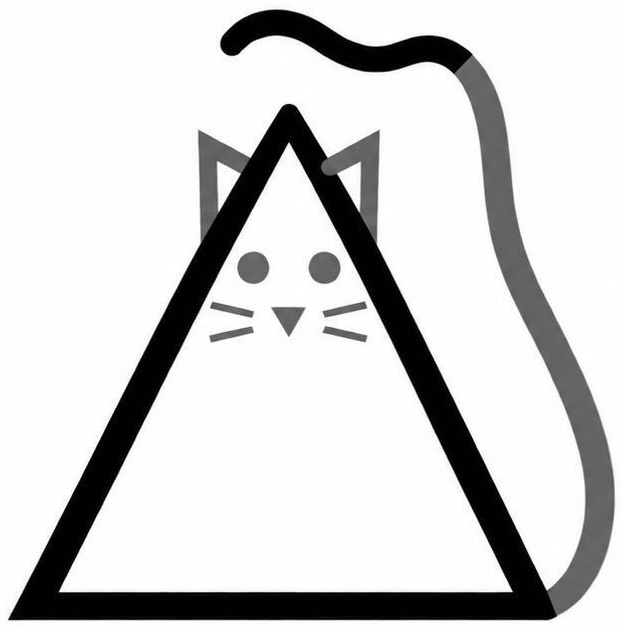}
}
\label{sec:stats}

As shown above, the RENCs are quite sensitive to the modeling of jet/QGP interactions.
This can be assessed qualitatively by visually comparing the RENC distributions, but we would like a quantitative measure of the ability of RENCs to distinguish different jet quenching models.
Unlike for standard event-by-event observables, where one typically uses discrimination measures based on the receiver operating characteristic (ROC) curve, for RENCs we need to treat the subtlety of intra-event statistical correlations.
This in turn requires the use of binned distributions, which will lead us to propose a modified triangular discrimination, which we call the Correlation-Aware Triangular (CAT) discrimination.

\subsection{Histogram Bins and Their Correlations}

Consider a continuous distribution $p(\Phi)$, where $\Phi$ represents the full event- or jet-level phase space.
This distribution is non-negative, $p(\Phi) \ge 0$, and normalized:
\begin{equation}
\label{eq:p_normalization}
    \int \df\Phi \, p(\Phi) = 1.
\end{equation}
To build histograms from this information, we can use a set of weight functions defined on $I$ bins:
\begin{equation}
\label{eq:weighted-indicators}
W = \{w_1(\Phi), w_2(\Phi), \cdots, w_I(\Phi)\},
\end{equation}
which determines the weight $w_i$ that event $\Phi$ contributes to bin $i$.

The choice of weight function and binning is very flexible.
For example, we can treat multiple histograms by letting $i$ run over the concatenated bin indices.
Similarly, we can treat the multi-variate case by letting $i$ be a multi-index that labels each dimension of the histogram.
Note that the weights need not be positive, though in all of our analyses, we assume:
\begin{equation}
\label{eq:total_weight}
\sum_{i=1}^I w_i(\Phi) = w_{\rm total},
\end{equation}
i.e.\ each event contributes the same total weight to the sum of histogram bins.
In cases where an event contributes less (or more) weight than $w_{\rm total}$, we can always add one or more ``overflow'' bins to restore normalization.
By the argument of \App{hierarchical_discrimination}, including these overflow bins can only improve discrimination performance, which is why we choose to enforce \Eq{total_weight}, though it is not strictly necessary.

For a standard single-valued observable $x(\Phi)$ that only returns one value per event, $w_i(\Phi)$ becomes an ordinary indicator function $\mathbbm{1}_i(\Phi)$ that returns 1 if $x(\Phi)$ lands in bin $i$ and 0 otherwise.
For the RENCs, though, an event contributes to multiple histogram bins in a weighted and correlated way.
When studying one RENC at a time, $w_{\rm total}$ will equal $1$, but if we concatenate $K$ RENCs, then $w_{\rm total}$ will equal $K$.

It is convenient to define expectation values over $\Phi$ as:
\begin{equation}
    \label{eq:expectation_value}
    \langle f \rangle_p = \int \df\Phi \, p(\Phi) \, f(\Phi).
\end{equation}
We are interested in the height $p_i$ of a histogram bin $i$, where one needs to remember that the subscript $i$ indexes the bin.
With the notation of \Eq{expectation_value}:
\begin{equation}
\label{eq:pi_def}
p_i = \langle w_i \rangle_p = \int \df\Phi \, p(\Phi) \, w_i(\Phi),
\end{equation}
which is the value of the bin weights.
We will also need information about the bin correlations $p_{ij}$:
\begin{equation}
\label{eq:pij_def}
p_{ij} = \langle w_i w_j \rangle_p = \int d\Phi \, p(\Phi) \, w_i(\Phi) \, w_j(\Phi),
\end{equation}
which involves computing the product of bin weights for single events and then taking the average over all events (distinct from taking the product of histogram heights $p_i \, p_j$).
For a standard single-valued observable, an event can only contribute to one bin, so the correlation matrix is diagonal:
\begin{equation}
\label{eq:single_valued_limit}
    p_{ij} = \int \df\Phi \, p(\Phi) \, \mathbbm{1}_i(\Phi) \, \mathbbm{1}_j(\Phi) = \int \df\Phi \, p(\Phi) \, \mathbbm{1}_i(\Phi) \, \delta_{ij} = p_i \, \delta_{ij}.
\end{equation}
For the RENCs, though, $p_{ij}$ has non-trivial off-diagonal entries, since a single event contributes to multiple bins.
Note that if we consider a concatenation of single-valued observables, there will be off-diagonal entries when $i$ and $j$ correspond to bins of different observables.

\subsection{Correlation-Aware Triangular Discrimination}
\label{sec:mod_chi}

Now consider two continuous distributions over phase space:  $p(\Phi)$ and $q(\Phi)$.
After binning the data with a set of weight functions, we want to quantify the difference between the histogram heights $p_i$ and $q_i$.
To do so, we use a modified version of the triangular discrimination, which we call the Correlation-Aware Triangular (CAT) discrimination:
\begin{equation}
\label{eq:modified_chi_squared}
    \widetilde{\Delta}[p,q] = \frac{1}{2} \sum_{ij}(p_i - q_i) \, \widetilde{C}^{-1}_{ij} \, (p_j - q_j),
\end{equation}
with a pseudo-covariance matrix given by: 
\begin{equation}
\label{eq:covariance_matrix}
    \widetilde{C}_{ij} = p_{ij} + q_{ij}.
\end{equation}
As discussed in \App{mod_cov}, $\widetilde{C}_{ij}$ differs from the true covariance matrix, but it shares some important properties.
When needed, we will use the notation $\widetilde{\Delta}[p,q; W]$ to clarify that \Eq{modified_chi_squared} is defined by a specific set of weight functions $W$.
Recall that $W$ could correspond to a concatenation of multiple histograms or a histogram in multiple variables.
Also note that we might need to include an overflow bin to ensure that the total weight condition of \Eq{total_weight} holds.

To understand why we are calling the CAT discrimination a modified version of the triangular discrimination, consider the case of a standard single-valued observable $x(\Phi)$ in the finely binned limit.
Replacing bin indices with continuous labels, we have:
\begin{equation}
\widetilde{\Delta}[p,q] \Rightarrow \frac{1}{2} \int \df x\, \df x' \big(p(x) - q(x)\big) \, C^{-1}(x,x') \, \big(p(x') - q(x')\big).
\end{equation}
Inserting \Eq{single_valued_limit} into \Eq{covariance_matrix}, the continuous limit yields:
\begin{equation}
C^{-1}(x,x') = \frac{\delta(x-x')}{p(x) + q(x)}.
\end{equation}
Thus, in this limit, our function is identical to the triangular discrimination~\cite{Topsoe:2000,Vincze:1981,LeCam:1986,hoecker2009tmvatoolkitmultivariate,Gras:2017jty}:
\begin{equation}
\label{eq:triangular_discrimination}
\widetilde{\Delta}[p,q] \Rightarrow \Delta[p,q] = \frac{1}{2} \int dx \frac{(p(x) - q(x))^2}{p(x) + q(x)}.
\end{equation}
We include the prefactor of 1/2, which some conventions omit, such that $\Delta[p,q]=1$ for distributions with non-overlapping support.

The triangular discrimination is a standard way to quantify the difference between two probability distributions $p(x)$ and $q(x)$.%
\footnote{As shown in \Reff{Gras:2017jty}, the triangular discrimination is closely related to the ``mutual information with the truth'' defined in \Reff{Larkoski:2014pca}.}
Assuming $p$ and $q$ are positive and normalized, the triangular discrimination satisfies the inequality:
\begin{equation}
    0 \leq \Delta[p,q] \leq 1,
\end{equation}
where 0 implies that the distributions are identical and 1 implies that the distributions have no overlapping support.
The CAT discrimination is also only equal to zero if the histograms are identical.
Despite the possibility of negative weights and off-diagonal terms in the pseudo-covariance matrix, the CAT discrimination satisfies the same  bounds:
\begin{equation}
\label{eq:chi_squared_range}
    0 \leq \widetilde{\Delta}[p,q] \leq 1.
\end{equation}
As shown in \App{max_power}, this bound relies crucially on properties of the pseudo-covariance matrix.

The statistical interpretation of the CAT discrimination is subtle.
Because $\widetilde{\Delta}$ depends on the off-diagonal terms in $\widetilde{C}_{ij}$, it is not a true statistical divergence.
In some ways, the form of $\widetilde{\Delta}$ is more reminiscent of a chi-squared function, though it differs in three crucial ways.
First, $p$ and $q$ are treated symmetrically in $\widetilde{C}_{ij}$, since we want to account for bin correlations in both distributions.
Second, as discussed in \App{mod_cov}, the pseudo-covariance matrix $\widetilde{C}_{ij}$ is missing subtraction terms expected of a true covariance matrix.
Third, $\widetilde{\Delta}$ is defined on (weighted) probabilities instead of on bin counts, such that the overall scaling with the total number of events is removed.
While these features are convenient for matching the behavior of the triangular discrimination, one should not interpret $\widetilde{\Delta}$ as being like a chi-squared function, despite the similarities.

\subsection{Comparing Observables}

Given two sets of weight functions $A = \{a_i(\Phi)\}_{i=1}^I$ and $B = \{b_j(\Phi)\}_{j=1}^J$, we can ask which one is more effective at distinguishing $p(\Phi)$ from $q(\Phi)$.
Answering this question in full generality is a bit subtle, since there are different statistical tests one can apply to histogram information.
That said, if
\begin{equation}
\label{eq:AvsB}
    \widetilde{\Delta}[p,q; A] > \widetilde{\Delta}[p,q; B],
\end{equation}
then we expect $A$ to yield more separation power than $B$.

The intuition for this claim is that if the experimental data were distributed according to $q(\Phi)$, then we could use $\widetilde{\Delta}$ as a test statistic to compare the observed data to an expected theory hypothesis $p(\Phi)$.
Whenever \Eq{AvsB} holds, we would expect larger values of this test statistic using $A$ compared to $B$.
In practice, one would likely use a chi-squared test statistic instead of $\widetilde{\Delta}$, and larger values of $\widetilde{\Delta}$ do not necessarily imply larger values of a chi-squared function.
It would be interesting to study the statistical properties of $\widetilde{\Delta}$ in detail, in the spirit of developing alternative test statistics~\cite{Ji:2019yca}.

One nice feature of our CAT discrimination is that it exhibits a nested hierarchy of discrimination performance.
As argued in \App{hierarchical_discrimination}, if we take the concatenation of the bins defined by $A$ and $B$, then $\widetilde{\Delta}$ for the union $A \cup B$ is larger than for either of the individual binnings:
\begin{equation}
\label{eq:a_union_b}
\widetilde{\Delta}[p,q; A \cup B] \geq \max \big\{ \widetilde{\Delta}[p,q; A], \widetilde{\Delta}[p,q; B] \big\}.
\end{equation}
This makes intuitive sense, since $A \cup B$ contains more information than $A$ or $B$ alone.
This is further evidence that $\widetilde{\Delta}[p,q; W]$ provides a good proxy for discrimination performance.

Finally, note that taking the union of the bins defined by $A$ and $B$ is in general different from taking their direct product, i.e.\ considering the joint distribution of $A$ and $B$.
Consider the case of two standard single-valued observables with joint probability distribution $p(x,y)$ and marginal distributions $p(x) = \int dy\, p(x,y)$ and $p(y) = \int dx\, p(x,y)$.
When taking the union of the $A$ bins for $x$ and $B$ bins for $y$, there will be non-trivial correlations between the bins, since the same event will populate both the $p(x)$ and $p(y)$ histograms.
When taking the direct product, by contrast, this corresponds to building a two-dimensional histogram of $p(x,y)$, for which each $\{x,y\}$ pair can be considered as an independent observation.
The analyses below are based on a direct-product-like structure, but we will still need to keep track of bin-to-bin correlations due to the non-i.i.d.\ nature of the data.

\section{Discriminating Jet Quenching Dynamics with Energy Correlators}
\label{sec:results}

Having introduced the CAT discrimination $\widetilde\Delta$ (\Sec{stats}) 
as a tool for quantifying discrimination power, we now apply it to the projected and resolved energy correlators (\Sec{rencs}) computed on our jet samples generated with JEWEL and Hybrid Model event generators (\Sec{models}).
For each PbPb model, we compare to its own $pp$ baseline, which is based on \textsc{Pythia~6.4}~\cite{Sjostrand:2006za, Zapp:2013vla} for JEWEL and involves \textsc{Pythia~8.2}~\cite{Sjostrand:2014zea} for the Hybrid Model.

\subsection{Discrimination with Fractional $N$-Point Projected Energy Correlators}

\begin{figure}[t]
    \centering 
    \includegraphics[width=0.75\textwidth]{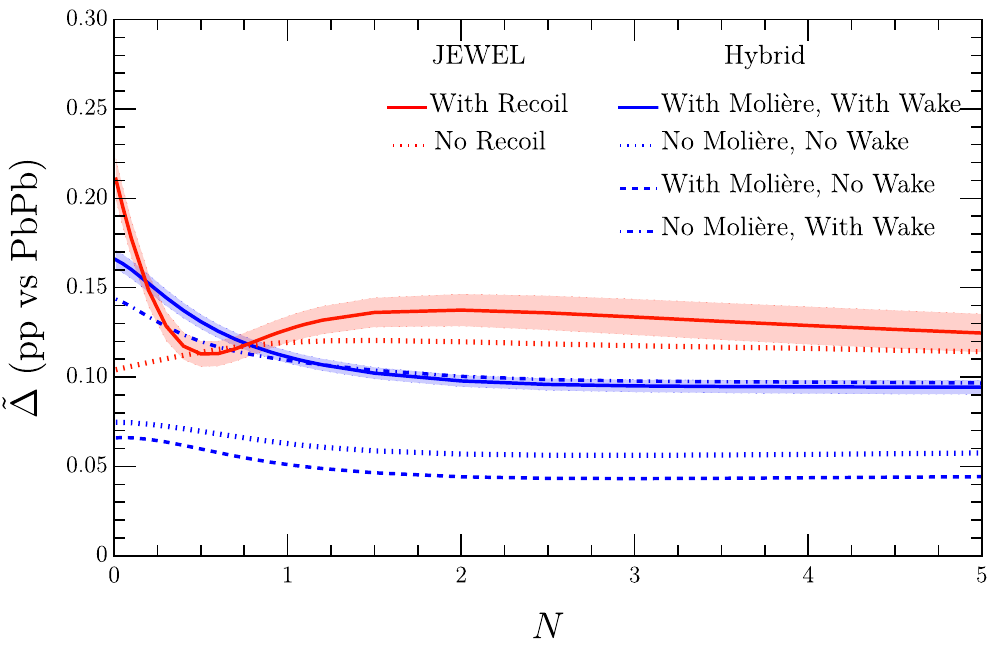}
    \caption{
        CAT discrimination for the projected energy correlator $\text{PENC}(R_1)$ characterizing the difference between samples simulated with {\jewel{}} (red) and the Hybrid Model (blue) compared to their respective pp baselines.
        Statistical uncertainties are obtained through the bootstrap procedure, and are for readability only shown for our default settings in these jet quenching models, i.e.~with all medium effects turned on.
        The discrimination between pp and PbPb is largest for $N<1$ and driven mostly by the medium response (recoil or wake).
    }
    \label{fig:delta_projected}
\end{figure}

We start with the projected energy correlators (PENCs) to quantify what values of $N$ provide the most discrimination between jets in pp and PbPb collisions.
The values for the CAT discrimination $\widetilde\Delta$ are shown in \Fig{delta_projected} for JEWEL (red curves) and the Hybrid Model (blue curves).
We only include the statistical uncertainty for our default case when all medium effects are turned on in the respective Monte Carlos, with the band obtained using a bootstrap procedure~\cite{efron1979bootstrap, ATLAS:2021kho, 2f76dc96-52a6-3325-91c8-0be4e73ad71d}. 
For each Monte Carlo sample, we construct 10 bootstrap replicas by drawing jets with replacement.
Each replica contains $m=50000$ jets for JEWEL and $m=20000$ jets for the Hybrid Model, with the latter choice limited by the available statistics. The PENC distributions are binned in 100 logarithmically spaced bins in the range $10^{-4} < R_1 < 1$, along with an explicit underflow and overflow bin. Note that the statistical uncertainty on $\widetilde\Delta$ decreases as $1/\sqrt{m}$ and increases with the number of bins. We have further verified that the values of $\widetilde\Delta$ are stable under variation of the singular-value cutoff used in pseudo-inverse from the default value of $10^
{-16}$ to $10^{-8}$, and we will use $10^{-16}$ for all subsequent results. 

\begin{figure}[t]
    \centering 
    \includegraphics[width=0.75\textwidth]{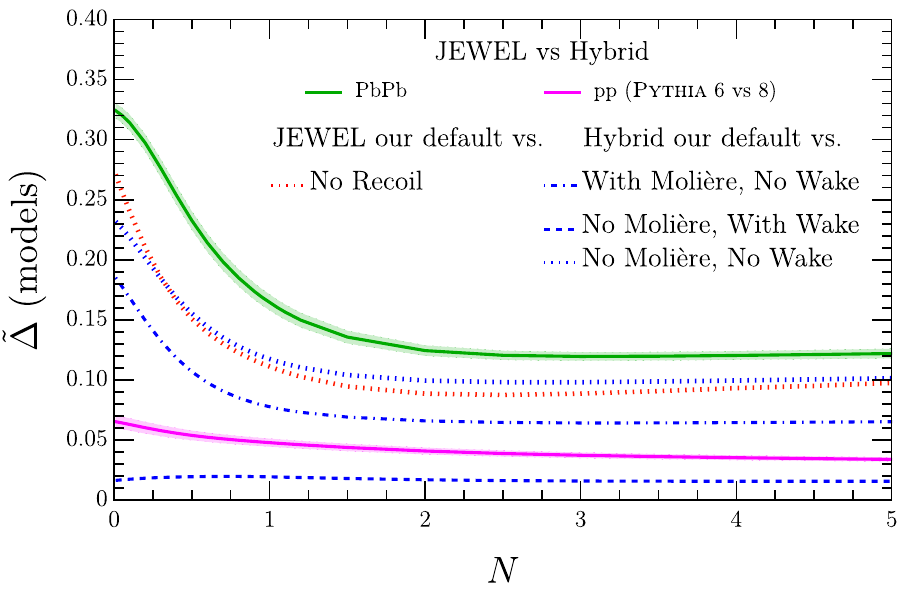}
    \caption{
        CAT discrimination for the projected correlator $\text{PENC}(R_1)$ comparing different medium settings within JEWEL (red) and the Hybrid Model (blue).
        We also show $\widetilde\Delta$ for JEWEL vs.~the Hybrid Model with our default settings (green) and the differences between the two pp samples (magenta) for these models from \pythia\ 6 and 8.
        The differences between the two models are particularly large for $N<1$ correlators, and even larger than the difference of each model with its own pp baseline in \Fig{delta_projected}. 
    }
    \label{fig:delta_projected_models}
\end{figure}

The dashed/dotted curves in \Fig{delta_projected} show the change in $\widetilde\Delta$ when certain settings are turned off, e.g.~recoil off in JEWEL (red dotted). For the Hybrid Model, $\widetilde\Delta$ is a monotonically decreasing function of $N$ and seems to be mostly constant for $N>2$, suggesting that little additional discrimination power is gained beyond that point. For JEWEL with recoil, $\widetilde\Delta$ has a minimum around $N \approx 0.5$, rises slowly up to $N \approx 2$ and more quickly for $N<0.5$. The discrimination power, as quantified by $\widetilde\Delta$, is largest for $N \to 0$. Without recoil, $\widetilde\Delta$ is nearly flat as a function of $N$, dropping slightly for $N<1$. Moreover, we find that $N \lesssim 0.5$ provides the most discrimination power, consistent with the analysis of \Reff{Budhraja:2025ulx}, particularly when the recoil or wake effects are included in the respective models. The enhanced discrimination at small $N$ is predominantly due to differences in multiplicity. As $N\to0$, the contact term at $R_1=0$ approaches the multiplicity. Removing this term and normalizing the remaining distribution reduces $\widetilde\Delta$ to nearly zero for both the JEWEL and Hybrid Model samples, showing that the normalized distributions at nonzero angles provide little discrimination for these values of $N$.

In \Fig{delta_projected_models} we investigate differences between the various settings of the respective jet quenching models, as well as the difference between JEWEL and Hybrid Model generators.
We compare to our default setting, where all medium effects are turned on.
This figure shows that in JEWEL the effect of medium recoils is clearly visible for $N<1$, with $\widetilde\Delta$ of up to 0.25, with more modest values of around 0.1 for $N>1$.
Similarly, in the Hybrid Model, we find that the differences are largest when Moli\`ere scatterings and the wake are turned off, with $\widetilde\Delta$ of almost 0.25 for small $N$ and around 0.1 for $N>1$.
The largest effect by far is from the wake, as turning only Moli\`ere scattering on/off results in a $\widetilde\Delta$ of only 0.02 for all $N$.

The solid green curve in \Fig{delta_projected_models} compares the JEWEL and Hybrid Model generators with each other, using our default settings in which all effects are turned on.
Interestingly, we find that the differences between these models are much larger than the difference of each of these models with its own pp baseline, for $N < 1$. For larger $N$, the difference between JEWEL and Hybrid remains larger than the difference between Hybrid and its pp baseline, but is comparable in size to the difference between JEWEL and its pp baseline. The pp baselines for these two models, obtained from Pythia 6 and 8 respectively, differ much less, with only a mild increase in $\widetilde\Delta$ towards small $N$.
This strongly motivates measurements to test these model differences.

\begin{figure}[!htbp]
    \centering 
        \begin{subfigure}{0.475\textwidth}
        \centering
        \includegraphics[width=\textwidth]{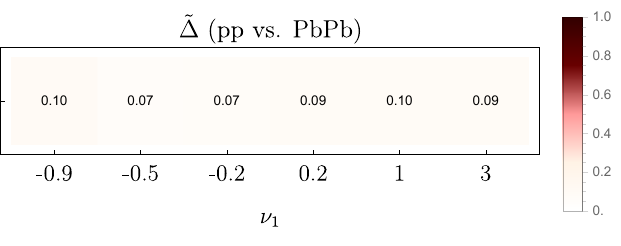}
        \vspace{-28pt}
        \caption{$R_1$ projection (independent of $\nu_2$)}
        \label{fig:delta_1d_rq}
    \end{subfigure}
    \\[11pt]
    \begin{subfigure}{0.475\textwidth}
        \centering
        \includegraphics[width=\textwidth]{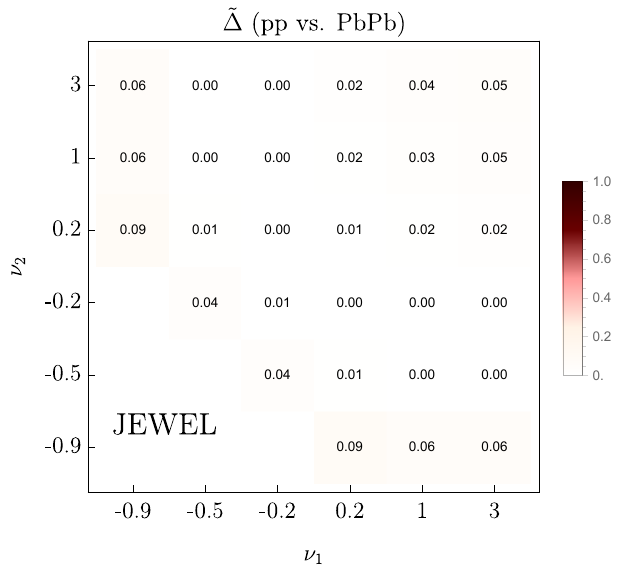}
        \vspace{-20pt}
        \caption{$\phi$ projection}
        \label{fig:delta_1d_phi}
    \end{subfigure}
    \hfill
    \begin{subfigure}{0.475\textwidth}
        \centering
        \includegraphics[width=\textwidth]{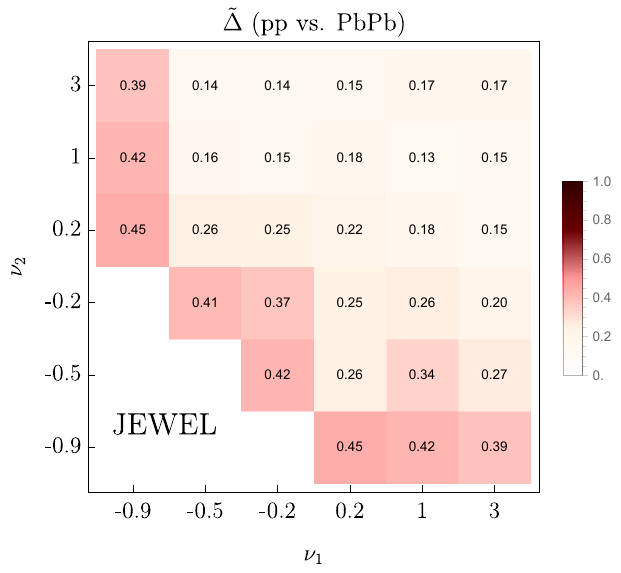}
        \vspace{-20pt}
        \caption{$(R_1,\phi)$ projection}
        \label{fig:delta_2d_rphi}
    \end{subfigure}
    \\[17pt]
    \begin{subfigure}{0.475\textwidth}
        \centering
        \includegraphics[width=\textwidth]{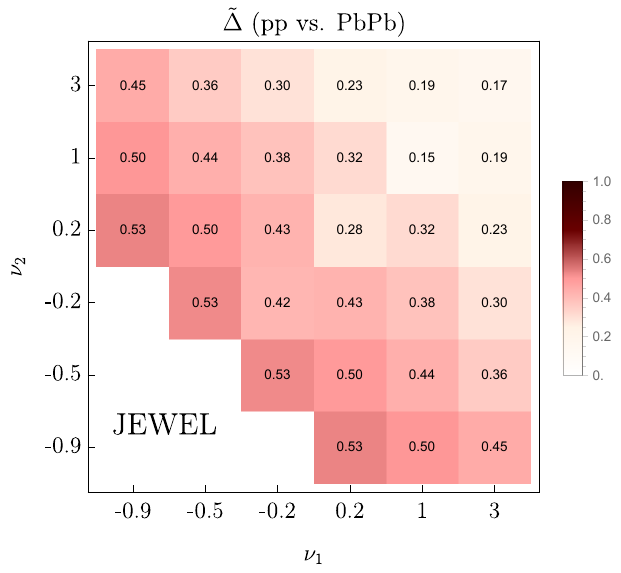}
        \vspace{-20pt}
        \caption{$(R_1,R_2)$ projection}
        \label{fig:delta_2d_rr}
    \end{subfigure}
    \hfill
    \begin{subfigure}{0.475\textwidth}
        \centering
        \includegraphics[width=\textwidth]{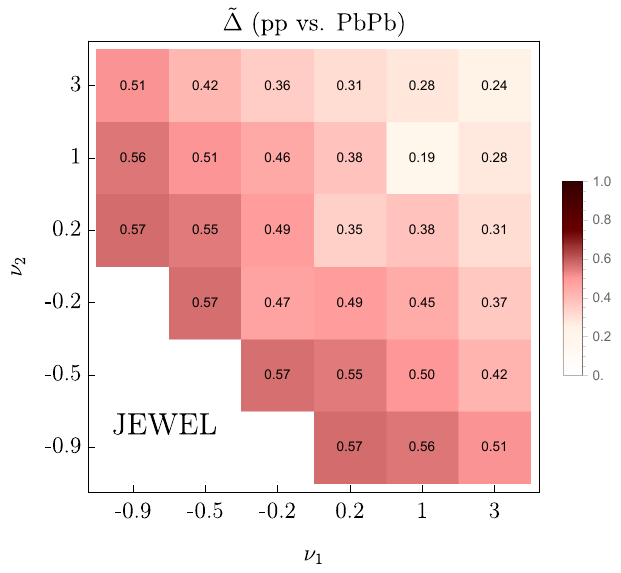}
        \vspace{-20pt}
        \caption{$(R_1,R_2,\phi)$ projection}
        \label{fig:delta_3d}
    \end{subfigure}
    \caption{
    CAT discrimination describing the difference between  JEWEL and pp, with the first resolved emission $R_1$ weighted by exponent $\nu_1$, the second emission $R_2$ by exponent $\nu_2$ and the relative angle $\phi$ between emissions.
    Shown are 1D projections (\protect\hyperlink{fig:delta_1d_rq}{(a)}, \protect\hyperlink{fig:delta_1d_phi}{(b)}), 2D projections (\protect\hyperlink{fig:delta_2d_rphi}{(c)}, \protect\hyperlink{fig:delta_2d_rr}{(d)}) and the resolved $(R_1,R_2,\phi)$ correlator \protect\hyperlink{fig:delta_3d}{(e)}.
    The difference is largest when $\nu_1$ or $\nu_2$ is negative.
    Although resolving both $R_1$ and $R_2$ or $R_1$ and $\phi$ improves the discrimination strongly compared to using a single variable, the gain from using all three is marginal.
    }
    \label{fig:delta_REPQC_Jewel}
\end{figure}

\subsection{Discrimination with Fractional-Point Resolved Energy Correlators}

\begin{figure}[!htb]
    \centering 
        \begin{subfigure}{0.475\textwidth}
        \centering
        \includegraphics[width=\textwidth]{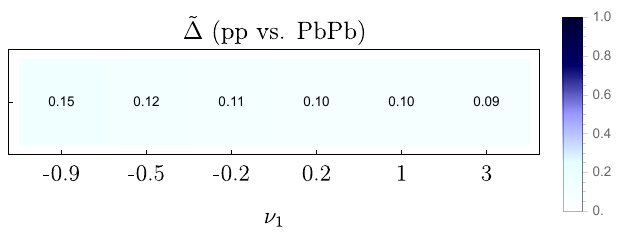}
        \vspace{-28pt}
        \caption{$R_1$ projection (independent of $\nu_2$)}
    \end{subfigure}
    \\[11pt]
    \begin{subfigure}{0.475\textwidth}
        \centering
        \includegraphics[width=\textwidth]{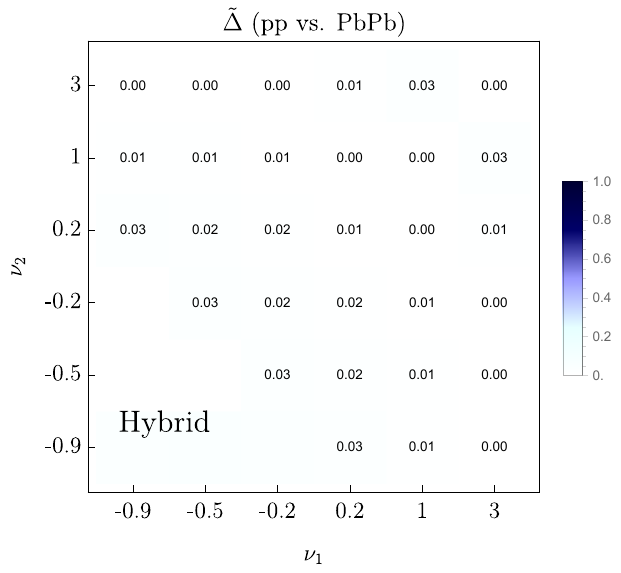}
        \vspace{-20pt}
        \caption{$\phi$ projection}
        \label{fig:delta_REPQC_Hybrid-b}
    \end{subfigure}
    \hfill
    \begin{subfigure}{0.475\textwidth}
        \centering
        \includegraphics[width=\textwidth]{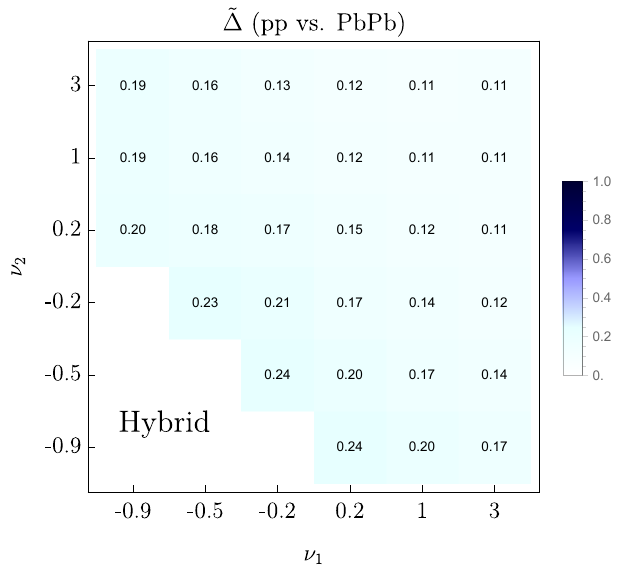}
        \vspace{-20pt}
        \caption{$(R_1,\phi)$ projection}
    \end{subfigure}
    \\[17pt]
    \begin{subfigure}{0.475\textwidth}
        \centering
        \includegraphics[width=\textwidth]{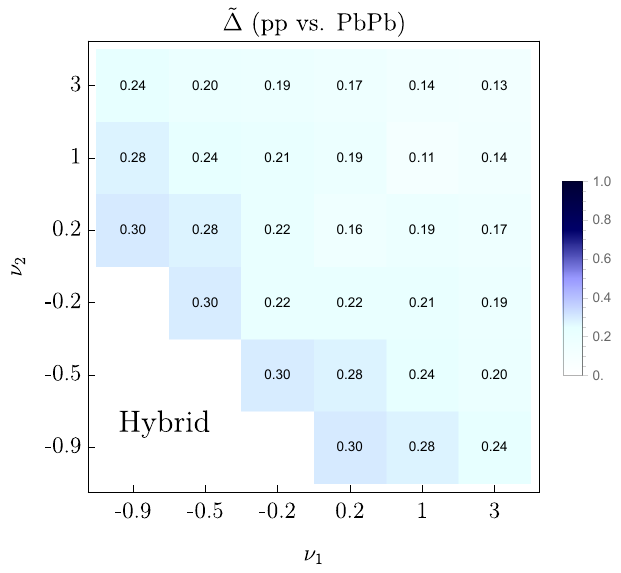}
        \vspace{-20pt}
        \caption{$(R_1,R_2)$ projection}
    \end{subfigure}
    \hfill
    \begin{subfigure}{0.475\textwidth}
        \centering
        \includegraphics[width=\textwidth]{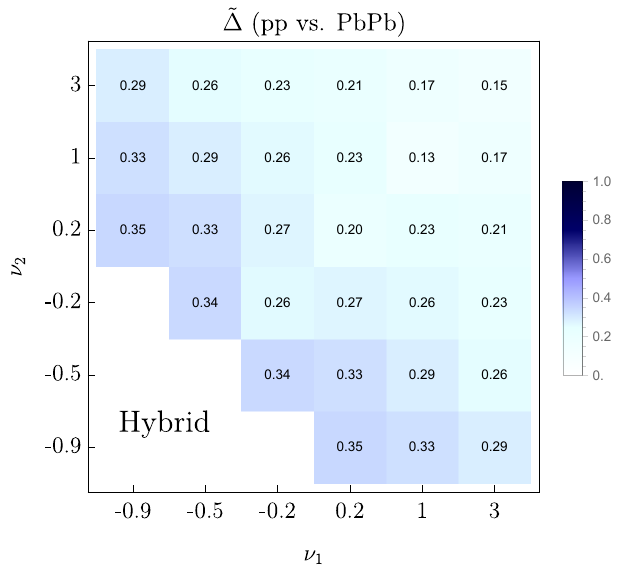}
        \vspace{-20pt}
        \caption{$(R_1,R_2,\phi)$ projection}
    \end{subfigure}
    \caption{
    Same as \Fig{delta_REPQC_Jewel} but for the Hybrid Model.
    The overall discrimination between PbPb and pp is smaller than for JEWEL, but shares the same features: $\widetilde\Delta$ increases when adding more resolved information and is largest when $\nu_1$ or $\nu_2$ is negative.
    }
    \label{fig:delta_REPQC_Hybrid}
\end{figure}

\begin{figure}[!htb]
    \centering 
        \begin{subfigure}{0.475\textwidth}
        \centering
        \includegraphics[width=\textwidth]{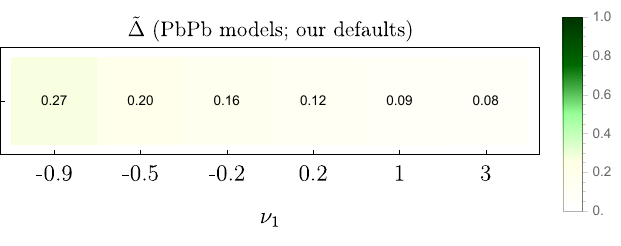}
        \vspace{-28pt}
        \caption{$R_1$ projection (independent of $\nu_2$)}
    \end{subfigure}
    \\[11pt]
    \begin{subfigure}{0.475\textwidth}
        \centering
        \includegraphics[width=\textwidth]{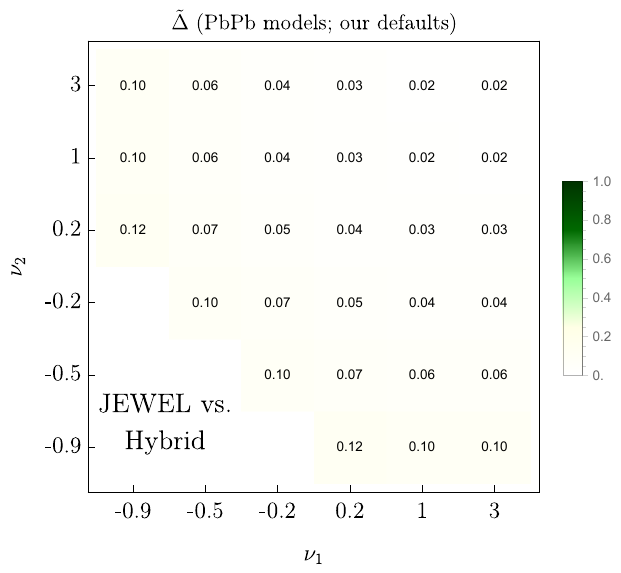}
        \vspace{-20pt}
        \caption{$\phi$ projection}
    \end{subfigure}
    \hfill
    \begin{subfigure}{0.475\textwidth}
        \centering
        \includegraphics[width=\textwidth]{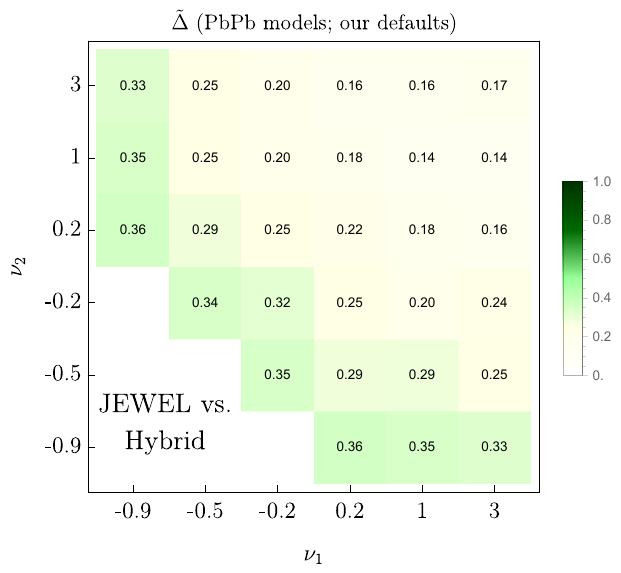}
        \vspace{-20pt}
        \caption{$(R_1,\phi)$ projection}
    \end{subfigure}
    \\[17pt]
    \begin{subfigure}{0.475\textwidth}
        \centering
        \includegraphics[width=\textwidth]{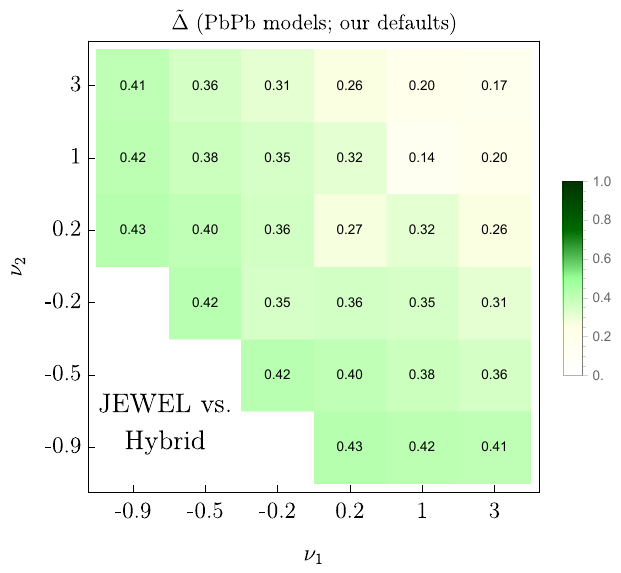}
        \vspace{-20pt}
        \caption{$(R_1,R_2)$ projection}
    \end{subfigure}
    \hfill
    \begin{subfigure}{0.475\textwidth}
        \centering
        \includegraphics[width=\textwidth]{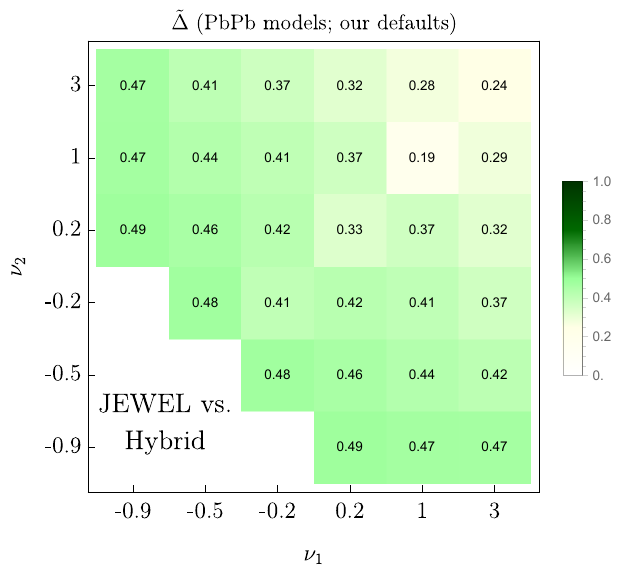}
        \vspace{-20pt}
        \caption{$(R_1,R_2,\phi)$ projection}
    \end{subfigure}
    \caption{
        Similar to \Figs{delta_REPQC_Jewel}{delta_REPQC_Hybrid} but now comparing JEWEL and Hybrid using our default settings.
        Interestingly, we find that the differences between these models are on par with their differences with their respective pp baselines.
    }
    \label{fig:delta_full_jw_hyb}
\end{figure}

Next, we move to the resolved energy correlators (RENCs).
While PENCs are only sensitive to a single (overall) angular scale, RENCs resolve more differential structure of the radiation.
We will show how adding more resolved information improves the discrimination ability, quantified by our CAT discrimination $\widetilde\Delta$.
This differential information will consist of the radial distance $R_1$ (with weight $\nu_1$) of one emission, the radial distance $R_2$ (with weight $\nu_2$) of a second emission and their relative angle $\phi$, and we will systematically increase the amount of resolved information.
Since the number of bins grows rapidly with the dimension of the
distribution, we use a considerably coarser binning for our resolved correlators than for the PENCs.
Concretely, we use 10 logarithmically spaced bins for both $R_1$ and $R_2$ in the range $10^{-3}<R_{1,2} < 1$, along with an explicit underflow and overflow bin for each, and 4 linearly spaced bins for $\phi \in [-\pi,\pi]$.
The same bins are then used for each variable in the one-, two- and three-dimensional distributions.
As a result, the values for $\widetilde\Delta$ obtained here for the projection onto $R_1$ will be lower than in the previous plots due to the coarser binning, and can be regarded as a conservative lower bound on the discrimination power.
We explore the dependence on the values of $\nu_1$ and $\nu_2$.
The results are shown in \Fig{delta_REPQC_Jewel} for comparing JEWEL to its pp baseline, and in \Fig{delta_REPQC_Hybrid} for the Hybrid Model compared to pp.
In \Fig{delta_full_jw_hyb} we compare JEWEL and Hybrid.
The bootstrap errors on the CAT discrimination are at most of the order of $0.01$ independent of the values of $\nu_1$ and $\nu_2$, and therefore not shown for the tabulated values in these figures.

We start in \Fig{delta_REPQC_Jewel} by showing $\widetilde\Delta$ for the difference between jets in pp and PbPb for the JEWEL generator, considering projections onto $R_1$ (or equivalently, $R_2$) alone, onto $\phi$ alone, the two-dimensional cases $(R_1,\phi)$ and $(R_1,R_2)$, and finally the resolved three-dimensional distribution $(R_1,R_2,\phi)$ of \Eq{double_projected_phi}.
The one-dimensional projection along $R_1$ reproduces qualitatively the same result as $\widetilde\Delta$ for the projected case shown in \Fig{delta_projected}, with small differences arising due to the coarser binning than in the PENC analysis. 
Resolving only the azimuthal angle $\phi$ between the two emissions, \Fig{delta_1d_phi}, provides similar discrimination power, reaching maximum discrimination when either $\nu_1$ or $\nu_2$ is negative.
Adding another variable, i.e.~$(R_1,\phi)$ or $(R_1,R_2)$, significantly increases $\widetilde\Delta$, with $(R_1,R_2)$ offering substantially larger discrimination power than $(R_1,\phi)$.\footnote{That the value increases is not  surprising, as this is a direct consequence of \Eq{a_union_b}.
However, the magnitude of the increase in $\widetilde\Delta$ compared to using a single variable highlights the benefit of resolving more information about the radiation.} 
While our results are symmetric under simultaneously interchanging $R_1 \leftrightarrow R_2$ and $\nu_1 \leftrightarrow \nu_2$, as we do not impose $R_1 > R_2$, the projection onto $(R_1,\phi)$ breaks this symmetry, leading to small differences when $\nu_1$ and $\nu_2$ are interchanged.
Moving on to the 3D case $(R_1,R_2,\phi)$ further increases $\widetilde\Delta$, however, the gain is mostly marginal, see \Fig{delta_3d}.
Qualitatively, we find that $\widetilde\Delta$ is largest when either $\nu_1$ or $\nu_2$ is negative.
Interestingly, the 3-point energy correlator in the literature is closest to the case $\nu_1 = \nu_2 =1$, which is the least discriminating.%
\footnote{One may wonder if the smaller CAT discrimination for $\nu_1=\nu_2$ is due to the symmetry of the covariance matrix in this case. However, we have verified that this is not so by computing $\widetilde\Delta$ with $R_1 \geq R_2$, finding the same value (within statistical uncertainties).}
Indeed, the discrimination power improves strongly when $\nu_1\neq \nu_2$ as the observable becomes simultaneously sensitive to hard, collinear and wide-angle soft radiation, especially when one of the weights $\nu_1,\nu_2$ is taken as positive while the other is negative.

Repeating this analysis for the jet samples obtained with Hybrid Model simulations, we find qualitatively similar results, i.e.~adding more variables increases the discrimination power and negative values for $\nu_1$ or $\nu_2$ provide the largest discrimination.
However, compared to JEWEL, we observe two major differences.
First,  the absolute size of discrimination as quantified by $\widetilde\Delta$ is smaller throughout; for instance, the three-dimensional case provides at most $\widetilde\Delta \approx 0.35$ compared to 0.57 for JEWEL.
Second, we find that the $\phi$-only projection, shown in  \Fig{delta_REPQC_Hybrid-b}, carries almost no information for the Hybrid Model, distinctly from the corresponding case in JEWEL, where it provides discrimination comparable to the radial projection.
This suggests that the azimuthal structure is quite distinct between these two generators and measurements of this observable may already provide some insight into the modeling of jet--medium interactions.

\begin{figure}[t]
    \centering 

    \begin{subfigure}{0.47\textwidth}
        \centering
        \includegraphics[width=\textwidth]{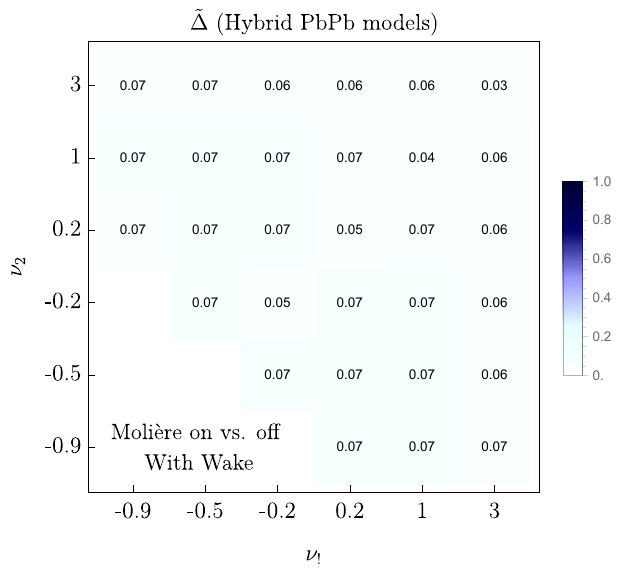}
        \caption{}
        \label{fig:delta_3d_wake}
    \end{subfigure}
    \hfill
    \begin{subfigure}{0.47\textwidth}
        \centering
        \includegraphics[width=\textwidth]{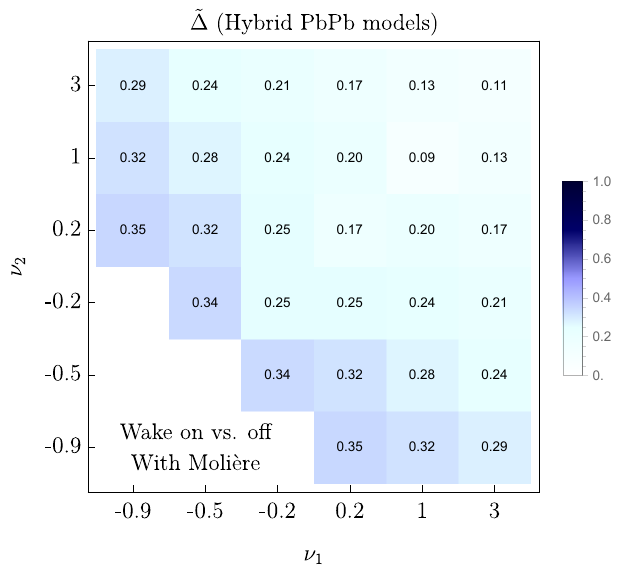}
        \caption{}
        \label{fig:delta_3d_elastic}
    \end{subfigure}

    \caption{
        The CAT discrimination for the resolved $(R_1,R_2,\phi)$ correlator in the Hybrid Model for various $\nu_1$ and $\nu_2$ when (a) comparing Moli\`ere scattering on/off in the presence of a wake and (b) comparing with/without the wake in the presence of Moli\`ere scattering.
    }    
    \label{fig:delta_hybrid_models}
\end{figure}

In \Fig{delta_hybrid_models}, we next assess the sensitivity of the resolved correlators to Molière scattering and the wake by switching each component on/off while keeping the other on.\footnote{We do not perform such a study for JEWEL with recoil turned on/off as momentum is not conserved without recoil. 
}
Compared to the projected case in \Fig{delta_projected_models}, resolving more details of the jet makes the differences larger, resulting in a $\widetilde\Delta$ of 0.07 for Moli\`ere scatterings and 0.34 for the wake.
Moreover, comparing \Fig{delta_3d_wake} to \Fig{delta_3d_elastic} suggests that while the signal of the wake is enhanced when either $\nu_1$ or $\nu_2$ is negative, the hard Moli\`ere scatterings do not have any preferred $\nu_1$ and $\nu_2$ values.\footnote{We have checked in the Hybrid Model that imposing a $p_T$ cut on the particles in a jet, with values up to 2 GeV, strongly suppresses the effect of wakes. As a result, $\widetilde\Delta$ becomes smaller, especially for $N<1$.
However, this does not enhance the ability to identify the effects of Moli\`ere scatterings in these jet samples.}

\begin{figure}[!htb]
    \centering 
        \begin{subfigure}{0.475\textwidth}
        \centering
        \includegraphics[width=\textwidth]{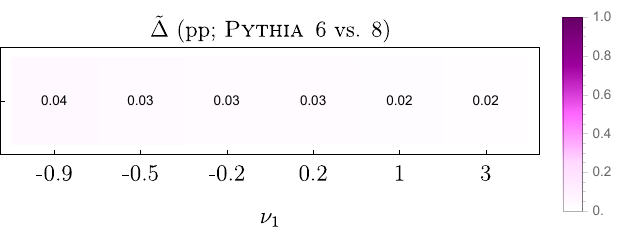}
        \vspace{-28pt}
        \caption{$R_1$ projection (independent of $\nu_2$)}
    \end{subfigure}
    \\[11pt]
    \begin{subfigure}{0.475\textwidth}
        \centering
        \includegraphics[width=\textwidth]{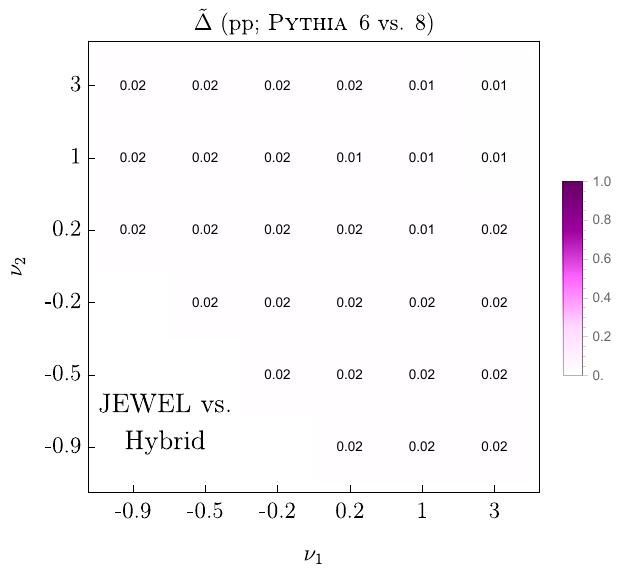}
        \vspace{-20pt}
        \caption{$\phi$ projection}
    \end{subfigure}
    \hfill
    \begin{subfigure}{0.475\textwidth}
        \centering
        \includegraphics[width=\textwidth]{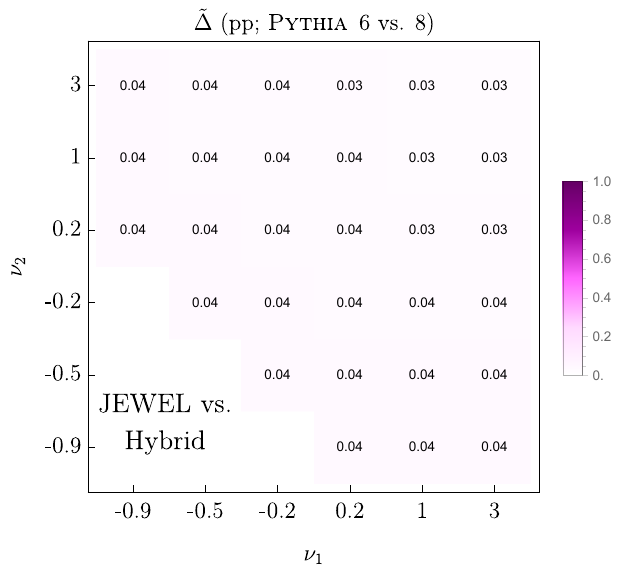}
        \vspace{-20pt}
        \caption{$(R_1,\phi)$ projection}
    \end{subfigure}
    \\[17pt]
    \begin{subfigure}{0.475\textwidth}
        \centering
        \includegraphics[width=\textwidth]{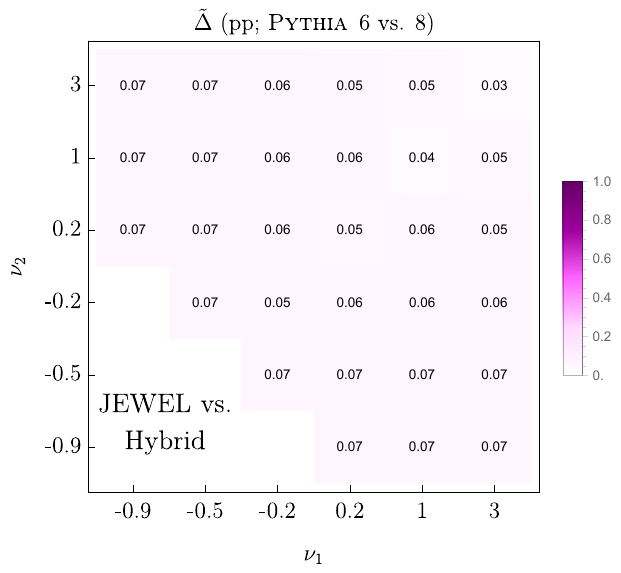}
        \vspace{-20pt}
        \caption{$(R_1,R_2)$ projection}
    \end{subfigure}
    \hfill
    \begin{subfigure}{0.475\textwidth}
        \centering
        \includegraphics[width=\textwidth]{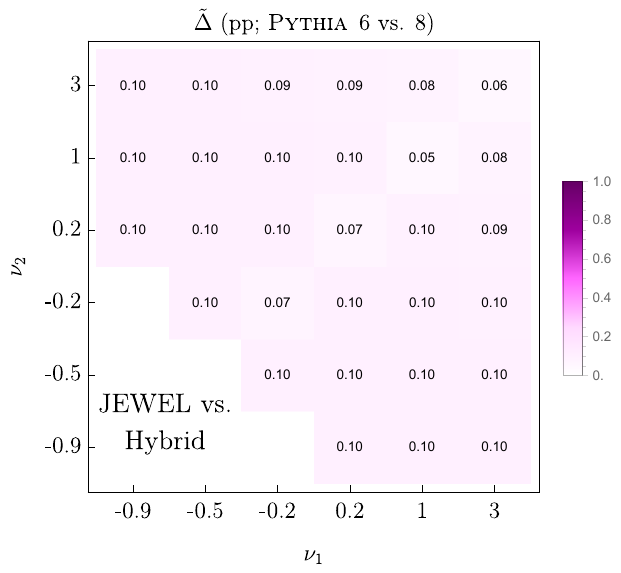}
        \vspace{-20pt}
        \caption{$(R_1,R_2,\phi)$ projection}
    \end{subfigure}
    \caption{
        CAT discrimination showing the differences between the pp baselines used in JEWEL (\textsc{Pythia} 6) and the Hybrid Model (\textsc{Pythia} 8).
    }
    \label{fig:delta_full_jw_hyb_pp}
\end{figure}

Finally, in \Fig{delta_full_jw_hyb} we compare  JEWEL and Hybrid with our default settings directly against each other, using the same sequence of projections.
We find that as more details of the radiation are resolved, $\widetilde\Delta$ increases.
However, unlike for the projected correlator in \Fig{delta_projected_models}, the difference between the models can be noticeably smaller than the difference between the individual models and their pp baselines.
In particular, the difference between JEWEL and its pp baseline is of similar size to the difference between JEWEL and Hybrid. The corresponding difference between the pp baselines, shown in \Fig{delta_full_jw_hyb_pp}, is much smaller with $\widetilde\Delta \lesssim 0.1$ throughout.

\section{Discussion and Conclusions}
\label{sec:conc}

In this work, we investigated the sensitivity of the computationally efficient energy correlators introduced in \Reff{Alipour-fard:2024szj} to different aspects of jet quenching phenomenology present in the Hybrid Model and \jewel{}. To quantify the sensitivity of these observables to the inclusion/exclusion of jet wakes, Moli\`ere scattering, and medium recoils, we introduced the Correlation-Aware Triangular (CAT) discrimination, $\widetilde{\Delta}$, a statistical measure that accounts for correlations between histogram bins arising from the contributions of individual statistical events to multiple bins.

We considered both projected energy correlators (PENCs), which characterize the angular distribution of energy through a single angular scale, and resolved energy correlators (RENCs), which retain additional information about the relative angular separations and orientations of particles within jets. Among PENCs, we found that analytically continuing the correlator's angular weight to $0<N<1$ enhances the discrimination between pp and PbPb jets, as well as between \jewel{} and the Hybrid Model. Much of this improvement arises from contact terms that are closely related to jet constituent multiplicity, indicating that small-$N$ PENCs are particularly sensitive to differences in particle production. Resolving additional angular information through RENCs further enhances the discrimination power, with 3-point RENCs revealing qualitatively distinct patterns of jet substructure modifications arising from the different treatments of jet--medium interactions in \jewel{} and the Hybrid Model.

An important finding of our analysis is that the differences between the \jewel{} and Hybrid Model calculations of PENCs and RENCs are comparable to, or even larger than, their respective differences from the corresponding pp baseline, as quantified by the CAT discrimination. These differences between models suggest that fractional correlator observables provide a vast phase space over which different aspects of jet quenching phenomenology can be made manifest, isolated, and studied. This motivates studying these observables using other jet quenching frameworks in order to investigate how different mechanisms of parton energy loss and medium response are reflected in the angular and momentum correlations within jets.

The computational efficiency of fractional PENCs and RENCs also makes them particularly well suited for analyses involving large datasets and the high particle multiplicities characteristic of heavy-ion collisions. Experimental measurements of fractional PENCs and RENCs across different collision systems, including PbPb, AuAu, and OO collisions at the LHC and RHIC, would provide complementary insight into how the internal structure of jets is modified as they pass through QGP droplets of different sizes and temperatures.

\begin{acknowledgments}
    We thank Sean Benevedes for helpful conversations about statistics.
    We thank Daniel Pablos, Jean du Plessis, Krishna Rajagopal, and Wilke van der Schee for useful discussions.
    This research was supported in part by grant NSF PHY-2309135 and the Gordon and Betty Moore Foundation Grant No.~2919.02 to the Kavli Institute for Theoretical Physics (KITP). 
    AB is supported by Funda\c{c}\~ao para a Ci\^encia e a Tecnologia (FCT), under ERC-PT A-Projects `Unveiling’, financed by PRR, NextGenerationEU.
    ASK is supported by the National Science Foundation Graduate Research Fellowship Program under Grant No.~2141064.
    JT is supported by the U.S.\ Department of Energy Office of High Energy Physics under grant number DE-SC0012567 and by the Simons Foundation through Investigator grant 929241; he also thanks the Institut des Hautes \'Etudes Scientifiques (IHES) and the Institut de Physique Th\'eorique (IPhT) for providing an inspiring sabbatical environment to initiate this research.
    The analysis in appendix A was inspired by interactions with Claude Opus 4.1, though the logic we present came from the authors, not from AI.
\end{acknowledgments}

\appendix

\section{Statistical Details}

In this appendix, we explain some of the statistical subtleties related to the CAT discrimination $\widetilde{\Delta}[p,q]$ from \Eq{modified_chi_squared}.

\subsection{Pseudo-Covariance Matrix}
\label{app:mod_cov}

In \Sec{mod_chi}, we defined $\widetilde{\Delta}[p,q]$ with the pseudo-covariance matrix $\widetilde{C}_{ij} = p_{ij} + q_{ij}$.
Importantly, $\widetilde{C}_{ij}$ shares properties with the true covariance matrix, which ensure that $\widetilde{\Delta}[p,q]$ is well behaved.

By ``true'' covariance matrix, we mean the covariance of the quantity
$p_i - q_i$ appearing in the numerator of $\widetilde{\Delta}[p,q]$.
One can think of $p_i - q_i$ as arising from sampling with equal probability from $p(\Phi)$ and $q(\Phi)$, and then filling histogram bin $i$ with weight $w_i(\Phi)$ for the $p$ samples and $-w_i(\Phi)$ for the $q$ samples.
This corresponds to a mixed distribution $p_{\rm mix}$ and mixed weight functions $w_{i, \rm mix}$ defined on both phase space $\Phi$ and a discrete index $s$:
\begin{equation}
\label{eq:p_mix}
    p_{\rm mix}(\Phi,s) = \frac{1}{2}\Big(p(\Phi)\, \delta_{s,1} + q(\Phi)\, \delta_{s,-1}  \Big), \qquad w_{i, \rm mix}(\Phi,s) = s \, w_i(\Phi),
\end{equation}
where $\delta_{s,\pm 1}$ is the Kronecker delta.
In this mixed space, expectation values are defined as:
\begin{equation}
    \langle f \rangle_{p_{\rm mix}} = \sum_{s = \pm 1} \int \df \Phi \, p_{\rm mix}(\Phi,s) \, f(\Phi,s).
\end{equation}
This yields the following histogram heights $p_i^{\rm mix}$ and correlations $p_{ij}^{\rm mix}$:
\begin{equation}
    p_i^{\rm mix} = \frac{p_i - q_i}{2}, \qquad
    p_{ij}^{\rm mix} = \frac{p_{ij} + q_{ij}}{2}.
\end{equation}
The true covariance matrix for $p_i^{\rm mix}$ is:
\begin{align}
C^{\rm mix}_{ij} &= p_{ij}^{\rm mix} - p_i^{\rm mix} p_j^{\rm mix} = \frac{1}{2} \left( p_{ij} + q_{ij} - \frac{(p_i - q_i)(p_j - q_j)}{2} \right).
\end{align}
We can therefore express the pseudo-covariance matrix in terms of the true covariance matrix as:
\begin{equation}
\label{eq:true_vs_pseudo_cov}
\widetilde{C}_{ij} = 2\, C^{\rm mix}_{ij} + \frac{(p_i - q_i)(p_j - q_j)}{2}.
\end{equation}

Despite the extra terms in \Eq{true_vs_pseudo_cov}, $\widetilde{C}_{ij}$ and $C^{\rm mix}_{ij}$ have similar properties.
Like the true covariance matrix, the pseudo-covariance matrix is positive semi-definite, meaning that it is symmetric and all of its eigenvalues are non-negative (i.e.~greater than or equal to zero).
To see this, note that $(p_i - q_i)(p_j - q_j)$ is an outer product of a vector with itself, so it is symmetric and its eigenvalues are non-negative (though most of them are zero), making it a positive semi-definite matrix.
The sum of two positive semi-definite matrices is also positive semi-definite, which proves that the pseudo-covariance matrix has only non-negative eigenvalues.

Because $\widetilde{\Delta}[p,q]$ involves $\widetilde{C}^{-1}_{ij}$, we have to worry about possible zero eigenvalues in the pseudo-covariance matrix.
As we now show, any zero eigenvector of $\widetilde{C}_{ij}$ must also be a zero eigenvector of $C^{\rm mix}_{ij}$, though the reverse is not necessarily true.
To see this, let $v_j$ be a zero eigenvector of $\widetilde{C}_{ij}$.
By \Eq{true_vs_pseudo_cov}:
\begin{equation}
\label{eq:candidate_zero}
\sum_j \left(2\,C^{\rm mix}_{ij} + \frac{1}{2}(p_i - q_i)(p_j - q_j)\right) \, v_j = 0.
\end{equation}
As discussed above, both $C^{\rm mix}_{ij}$ and $(p_i - q_i)(p_j - q_j)$ have non-negative eigenvalues.
Therefore, the only way for \Eq{candidate_zero} to hold is if $v_j$ is also a zero eigenvector of  both $C^{\rm mix}_{ij}$ and $(p_i - q_i)(p_j - q_j)$, completing the proof.

The fact that $v_j$ is a zero eigenvector of $(p_i - q_i)(p_j - q_j)$ is crucial for computing $\widetilde{\Delta}[p,q]$.
In particular, we can perform a shift on $\widetilde{\Delta}[p,q]$ as follows:
\begin{equation}
\label{eq:removing_zero_eigenvalue}
    \frac{1}{2} \sum_{ij}(p_i - q_i) \, \left(\widetilde{C}^{-1}_{ij} - \lambda^{-1}_0 \, v_i v_j \right) \, (p_j - q_j),
\end{equation}
where one can think of $\lambda_0$ (with some regularization) as being the would-be worrisome zero eigenvalue of $\widetilde{C}_{ij}$.
This $\lambda^{-1}_0$ drops out of \Eq{removing_zero_eigenvalue} because $\sum_j v_j (p_j - q_j) = 0$.
When computing $\widetilde{\Delta}[p,q]$ in practice, it is convenient to take the pseudo-inverse of $\widetilde{C}_{ij}$ to perform this shift automatically.

Finally, it is worth mentioning an alternative definition for the ``true'' covariance matrix based on treating $p_i$ and $q_i$ as independent quantities.
Summing their independent covariances yields:
\begin{equation}
\label{eq:alt_C}
    C^{\rm ind}_{ij} = p_{ij} - p_i \, p_j + q_{ij} - q_i \, q_j = \widetilde{C}_{ij} - p_i \, p_j  - q_i \, q_j.
\end{equation}
The reason this differs from $C^{\rm mix}_{ij}$ is that $C^{\rm ind}_{ij}$ assumes sampling independently from $p(\Phi)$ and $q(\Phi)$, while $C^{\rm mix}_{ij}$ assumes sampling from the mixed distribution $p_{\rm mix}(\Phi,s)$ in \Eq{p_mix}.
In particular, when sampling events from the mixed distribution, the number of events from $p(\Phi)$ and $q(\Phi)$ might not be the same.
Despite this counter-intuitive behavior, using $C^{\rm mix}_{ij}$ instead of $C^{\rm ind}_{ij}$ greatly simplifies the proof in \App{max_power} below.

\subsection{Maximum Discrimination Power}
\label{app:max_power}

In \Eq{chi_squared_range}, we claimed that $\widetilde{\Delta}[p,q]$ can be at most 1.
While this might seem intuitive from its relationship to the triangular discrimination, the proof strategy is quite different.

First, it is worth revisiting the proof that the triangular discrimination is bounded by 1.
We can rewrite \Eq{triangular_discrimination} in the following suggestive form:
\begin{equation}
\Delta[p,q] = \frac{1}{2} \int \df x \, \frac{(p(x) + q(x))^2 - 4 \, p(x) \, q(x)}{p(x) + q(x)} = \int \df x \left(\frac{p(x) + q(x)}{2} - \frac{2 \, p(x) \, q(x)}{p(x) + q(x)} \right).
\end{equation}
Because $p(x)$ and $q(x)$ are each normalized to one, this simplifies to: 
\begin{equation}
\label{eq:delta_simplification}
\Delta[p,q] = 1 - \int \df x\, \frac{2 \, p(x) q(x)}{p(x) + q(x)}.
\end{equation}
This last integral is positive, because probability densities are positive, which implies that: 
\begin{equation}
\label{eq:triangular_bound}
    \Delta[p,q] \leq 1, 
\end{equation}
completing the proof.

The above logic does not appear to generalize to the CAT discrimination, but we can nevertheless derive the same bound by directly computing the inverse of the pseudo-covariance matrix.
Dropping the ``mix'' superscript on $C^{\rm mix}$ to lighten the notation and shifting around factors of two, \Eq{true_vs_pseudo_cov} can be rewritten as:
\begin{equation}
    \frac{1}{2} \, \widetilde{C}_{ij} = C_{ij} + u_i \, u_j, \qquad u_i = \frac{p_i - q_i}{2}.
\end{equation}
In terms of the vector $u_i$, the CAT discrimination takes the form:
\begin{equation}
\label{eq:alt_tilde_delta}
    \widetilde{\Delta}[p,q] = 2 \sum_{ij} u_i \, \widetilde{C}_{ij}^{-1} \, u_j.
\end{equation}
Using the Sherman-Morrison formula to compute the inverse of the pseudo-covariance matrix:
\begin{equation}
\label{eq:sherman_morrison}
2 \, \widetilde{C}^{-1}_{ij} = C^{-1}_{ij} - \frac{U_i \, U_j}{1 + X}, \qquad U_i = \sum_{j} C_{ij}^{-1} \, u_j, \qquad X = \sum_i u_i \, U_i,
\end{equation}
where $C^{-1}_{ij}$ stands for the regularized pseudo-inverse:  $(C+\epsilon \, I)^{-1}$ with $\epsilon \to 0$ taken at the end of the calculation.
Inserting \Eq{sherman_morrison} into \Eq{alt_tilde_delta} yields:
\begin{equation}
\widetilde{\Delta}[p,q] = X - \frac{X^2}{1+X} = \frac{X}{1+X}.
\end{equation}
Since the true covariance matrix is positive semi-definite, $X \in [0, \infty)$.
The CAT discrimination grows monotonically with $X$, so the extreme values of $X$ yield the possible range for $\widetilde{\Delta}$:
\begin{equation}
    \widetilde{\Delta}[p,q] \in [0,1],
\end{equation}
as claimed in \Eq{chi_squared_range}.

\subsection{Hierarchical Discrimination Behavior}
\label{app:hierarchical_discrimination}

In \Eq{a_union_b}, we claimed that $\widetilde{\Delta}[p,q; A \cup B]$ is at least as large as $\widetilde{\Delta}[p,q;A]$ or $\widetilde{\Delta}[p,q;B]$ individually.
In words, if you combine information from two sources, then you expect the discrimination performance to be at least as good as from each source individually.
Proving this is subtle, however, due to correlations between $A$ and $B$.
Throughout this derivation, matrix inverses really correspond to pseudo-inverses, following the discussion around \Eq{removing_zero_eigenvalue}.

To emphasize these correlations, it is convenient to express the CAT discrimination for the union $A \cup B$ in a short-hand notation: 
\begin{equation}
\label{eq:a_cup_b_simple}
2 \, \widetilde{\Delta}[p,q; A \cup B] = V^T_A \, (\widetilde{C}^{-1})_{AA} \, V_A + V^T_A \, (\widetilde{C}^{-1})_{AB} \, V_B + V^T_B \, (\widetilde{C}^{-1})_{BA} \, V_A + V^T_B \, (\widetilde{C}^{-1})_{BB} \, V_B,
\end{equation}
where the subscripts correspond to whether we are summing over the  bin indices corresponding to $A$ or $B$, and $V_A = p_A - q_A$.
Writing the $A \cup B$ covariance matrix in block form:
\begin{equation}
\widetilde{C} = \left(  \begin{array}{cc} \widetilde{C}_{AA} & \widetilde{C}_{AB} \\ \widetilde{C}_{BA} & \widetilde{C}_{BB} \end{array} \right),
\end{equation}
we can compute the inverse of this matrix using the Woodbury formula.
Crucially, there is a difference between $(\widetilde{C}^{-1})_{AA}$ (the $AA$ block of the $A \cup B$ inverse pseudo-covariance matrix) and $(\widetilde{C}_{AA})^{-1}$ (the inverse pseudo-covariance matrix for $A$ alone).
It is convenient to express the matrix inverse in terms of its $BB$ block: 
\begin{equation}
    (\widetilde{C}^{-1})_{BB} = \left(  \widetilde{C}_{BB} - \widetilde{C}_{BA} \widetilde{C}_{AA}^{-1} \widetilde{C}_{AB} \right)^{-1} \equiv Y,
\end{equation}
such that the remaining entries of the inverse are:
\begin{align}
    (\widetilde{C}^{-1})_{AA} &= (\widetilde{C}_{AA})^{-1} + (\widetilde{C}_{AA})^{-1} \, \widetilde{C}_{AB} \, Y \,  \widetilde{C}_{BA} \, (\widetilde{C}_{AA})^{-1},\\
    (\widetilde{C}^{-1})_{AB} & = - (\widetilde{C}_{AA})^{-1} \, \widetilde{C}_{AB} \, Y,\\
    (\widetilde{C}^{-1})_{BA} & = - Y \, \widetilde{C}_{B
    A}\,  (\widetilde{C}_{AA})^{-1}.
\end{align}

Plugging these results into \Eq{a_cup_b_simple}, we have:
\begin{equation}
\label{eq:a_cup_b_almost_there}
2\, \widetilde{\Delta}[p,q; A \cup B] = V_A^T \, (\widetilde{C}_{AA})^{-1} \, V_A + \Big(V_B - \widetilde{C}_{BA} (\widetilde{C}_{AA})^{-1} V_A\Big)^T Y \, \Big(V_B - \widetilde{C}_{BA} (\widetilde{C}_{AA})^{-1} V_A\Big).
\end{equation}
We recognize the first term as twice $\widetilde{\Delta}[p,q; A]$, the CAT discrimination for $A$ alone.
Since $\widetilde{C}$ has non-negative eigenvalues, any matrix expectation value of $Y$ will also be non-negative.
Since the second term in \Eq{a_cup_b_almost_there} is such a matrix expectation value, we arrive at the desired inequality:
\begin{equation}
    \widetilde{\Delta}[p,q; A \cup B] \ge \widetilde{\Delta}[p,q; A].
\end{equation}
This result holds equally well when swapping $A$ and $B$, completing the proof of \Eq{a_union_b}.

\bibliographystyle{JHEP}
\bibliography{biblio.bib}

\end{document}